\documentclass[sigconf]{acmart}
\AtBeginDocument{%
  }

\acmConference[Accepted by E-ENERGY ’27]{The ACM International Conference on Future and Sustainable Energy Systems}{June 5–-11, 2027}{Atlanta, USA }

\usepackage{subcaption}
\usepackage{multirow}
\usepackage{amsmath}
\allowdisplaybreaks

\def\blue{\color{black}}

\begin{document}

\title{Consumer Carbon Preferences in Electricity Markets: A Carbon-Cap Perspective and Its Comparison to the Carbon-Cost}


\author{Wenqian Jiang, Yuhao Chen, Line Roald}
\affiliation{%
  \institution{University of Wisconsin-Madison, Department of Electrical and Computer Engineering}
  \city{Madison}
  \state{Wisconsin}
  \country{USA}
}
\email{wenqian.jiang@wisc.edu, yuhao.chen@wisc.edu, roald@wisc.edu}



\begin{abstract}
A growing number of electricity consumers are becoming carbon-sensitive. They are willing to shift loads across time or space, or pay a premium for cleaner power. However, two critical gaps prevent them from turning this sensitivity into real-world emission reduction impact: accurate carbon accounting attributed to electricity usage (also as required for Scope 2 reporting under the Greenhouse Gas Protocol) and tools to credibly signal carbon preferences in a way that influences real-time generation dispatch. To address these gaps, this paper introduces a novel carbon-aware market clearing model. The model adopts a well‑defined carbon allocation mechanism in a previously proposed carbon cost model to enable transparent carbon accounting for electricity use. Unlike the carbon cost model that incorporates carbon costs [\$/tCO$_2$] into the objective to express consumers' carbon preferences, our model allows consumers to submit carbon caps [tCO$2$/MWh] as constraints. These caps limit the maximum acceptable emission intensity of unit power consumed. {\blue Through an equivalent equilibrium analysis, we establish key properties of the proposed model. In particular, we prove that consumers with stricter carbon caps face relatively higher carbon-adjusted prices and introduce the concept of carbon congestion fees caused by binding carbon caps. We further show that there are systemic differences in how carbon caps and carbon costs distribute carbon-adjusted payments from consumers to generators. Our numerical results demonstrate that carbon caps yield lower carbon-adjusted prices for most consumers, leading to higher total consumption and system-level emissions. Carbon caps also shift generator profits across technologies, with natural gas generators generally benefiting more and renewable generators less than under carbon costs, potentially creating different longer-term investment incentives.
}

\end{abstract}




\maketitle

\section{Introduction}

A growing number of electricity consumers are concerned about the carbon emissions associated with their electricity usage. These consumers, such as data centers of big technology companies (e.g., Google and Microsoft \cite{Googlecommit, Microsoftcommit}), green residential consumers (e.g., utility green pricing \cite{knapp2020will}), and hydrogen producers \cite{zhang2020flexible, ricks2023minimizing}, are willing to adapt their loads across time and/or space, or to pay a premium for access to low-carbon electricity.



Despite their strong carbon sensitivity, consumers find it difficult to translate their willingness into tangible emission reduction impact. On the one hand, they lack clear visibility into the carbon footprint tied to their electricity usage. From a system perspective, operators similarly lack standardized, high-resolution, and equitable frameworks to attribute these emissions, given the physical decoupling where emissions occur on the supply side while consumption takes place on the demand side. Without such accurate carbon accounting signals, it remains challenging for consumers to make informed decisions regarding when, where, and how to adapt their electricity use. On the other hand, consumers require actionable tools to signal their carbon preferences so as to directly influence real-time generation dispatch and system emissions. However, existing electricity market-clearing mechanisms rely primarily on either cost minimization or social welfare maximization, offering limited avenues for consumers to explicitly incorporate their carbon preferences. Consequently, these preferences remain largely unreflected in real-time dispatch decisions.

We therefore explore how consumer carbon preferences can be internalized into the electricity markets and design a framework for carbon accounting of electricity use. Specifically, we adopt the carbon allocation mechanism proposed in \cite{jiang2026consumer}, but allow consumers to submit their carbon preferences in the form of quantity-based carbon caps rather than price-based carbon costs. These carbon caps limit the maximum acceptable emission intensity per unit electricity use. By introducing a novel carbon-cap perspective and comparing it with the previously proposed carbon-cost perspective, we derive insights for evolving electricity markets to accommodate carbon-sensitive consumers and contribute to carbon accounting and reduction of electricity consumption.


\subsection{Related Work}
Carbon-sensitive consumers have limited options to reduce the carbon footprint of their electricity. 
Currently, such carbon‑sensitive consumers rely primarily on indirect methods, such as renewable energy certificates (RECs) described in the Greenhouse Gas (GHG) Protocol \cite{GHGp2}, to estimate and mitigate their electricity‑related emissions. In such methods, consumers can purchase RECs \cite{USEP,EECS,ruiz_manuel_quantitative_2023,OShaughnessy2025VoluntaryPower}, often coupled with power purchase agreements (PPAs) \cite{ruiz_manuel_quantitative_2023,mili_green_2025,Sundaramoorthy2024PPA}, to claim that they are carbon-free. Crucially, these methods remain decoupled from real‑time electricity markets, which limits their ability to influence real‑time generation dispatch and consumption patterns, and therefore the resulting carbon emissions \cite{xu_system-level_2024}.
Another option frequently employed by carbon-sensitive consumers is to locally optimize their consumption patterns based on externally provided carbon intensity signals such as average or locational marginal carbon emissions \cite{lindberg2021guide,sukprasert2024implications, gorka2025electricityemissions,jiang2026can, cho2026pglib}. While such carbon-aware load shifting has been studied in the context of data centers \cite{lindberg2020environmental, zheng2020mitigating, wiesner2021let, radovanovic2022carbon, acun2023carbon, cao2022toward}, hydrogen production \cite{ricks2023minimizing, zhang2020flexible}, and residential and commercial electricity usage \cite{present2024choosing, vader2022operational,goldstein2020carbon, tabors2021methodology}, it has several fundamental limitations. For example, load shifting typically relies on carbon signals derived from the previous market clearing process. To ensure that these carbon signals remain valid, that is, to prevent the set of active constraints from changing, consumers can only adjust their loads in sufficiently small steps. This means they can influence only the dispatch of the marginal generator, rather than reordering the merit order (as, e.g., a carbon tax does).
Besides, because load shifting is done independently by individual loads, it does not inherently coordinate shifting action in a way that leads to system-level emission reductions \cite{gorka2025electricityemissions}.   

Another way is to convey consumers' carbon preferences to the electricity market.
A few examples of carbon-aware market clearing with consumer preferences exist in the literature. In \cite{chen2024carbon}, a carbon flow method \cite{kang2015carbon} is integrated into the market clearing to allow consumers to express carbon preferences via explicit emission limits. However, the carbon flow method for carbon accounting inherently leads to a non-convex market structure, which poses significant challenges in analyzing how these emission limits impact locational electricity prices, thereby complicating the assessment of market fairness and properties. In contrast, the market clearing model in \cite{jiang2026consumer, JIANG2025101870} allows consumers to express their carbon preferences in the form of a carbon cost and designs a linear carbon allocation mechanism that directly assigns carbon emissions from generators to consumers. By adopting the same carbon allocation idea, instead of allowing consumers to express their carbon preferences in the form of a carbon cost, expressed as \$/tCO$2$, our paper considers a different way, i.e., a cap on the average carbon emissions the consumer is willing to accept, expressed as tCO$2$/MWh. 

To achieve effective emission reductions, consumers also need to know the carbon emissions attributable to their own electricity consumption. The GHG Protocol Scope 2 Guidance \cite{GHGp2} provides two mechanisms for carbon accounting of electricity use: market-based accounting based on RECs, and location-based accounting based on average carbon emissions. However, these two methods lack either temporal or spatial resolution, making it difficult for consumers to use such accounting information to achieve effective carbon reduction. {\blue In addition, because carbon emissions are typically accounted for ex post, after market clearing, these methods have limited ability to directly influence real-time generation dispatch and the corresponding emissions.} An alternative approach is to allocate carbon emissions from generators to consumers through the carbon flow method \cite{kang2015carbon}. One challenge of this method is that it remains unclear whether the proportional sharing principle \cite{kirschen1997contributions, bialek1996tracing}, which is essential to the carbon flow method, constitutes the "correct" definition of power and carbon flow tracing. Moreover, the results in \cite{gorka2025electricityemissions} show that using this information for load shifting cannot achieve effective carbon reductions. Unlike the methods discussed above, this paper adopts a carbon allocation approach that assigns emissions directly from generators to consumers through market clearing, as proposed in \cite{JIANG2025101870, jiang2026consumer}.

\subsection{Our Contributions}
Our contributions can be summarized as follows:

{\blue 1) We propose carbon caps as an alternative way for consumers to express their carbon preferences in electricity markets, and analyze the resulting market-clearing properties. We adopt a similar equilibrium analysis as the one used for the analysis of the market clearing with carbon costs in \cite{jiang2026consumer} and demonstrate that market clearing with either carbon caps and carbon costs satisfies similar market properties. However,
the carbon cap formulation requires new and different proof techniques due to the additional dual variables introduced by carbon cap constraints, especially to prove that consumers with lower carbon caps (i.e. lower tolerance for emissions) will pay relatively higher carbon-adjusted prices. 

2) We provide a systematic comparison of the differences between the carbon cap and carbon cost mechanisms.

Our \emph{theoretical analysis} shows that the carbon cap model introduces a carbon congestion fee caused by binding carbon cap constraints, which is not present in the carbon cost model. This fundamentally impacts the carbon-related payments from consumers to generators.
Under the carbon cap model, consumer carbon payments are directly transferred to generators. In contrast, under the carbon cost model, consumers additionally incur a carbon cost term, creating an additional revenue stream that could, for example, be leveraged for investments in low-carbon resources. 

Our \emph{numerical comparison} of carbon costs vs carbon caps is based on a simulation where we calibrate each consumer's carbon cap to its realized average emission intensity under the carbon cost model. Under this calibration, carbon caps yield lower carbon-adjusted prices for most consumers, leading to higher total consumption and system-level emissions. Further, carbon caps also shift generator profits across technologies, with natural gas generators generally benefiting more and renewable generators less than under carbon costs, potentially creating different longer-term investment incentives.}

The remainder of the paper is organized as follows. Section \ref{sec2} introduces our proposed market-clearing model with consumer-based carbon caps, presents the equivalent equilibrium formulation, and highlights carbon-adjusted prices as well as their properties. Section \ref{sec3} derives the ordering relationship of carbon adjustments for consumers. Section \ref{sec4} compares two choices for consumer carbon preferences: carbon costs \cite{JIANG2025101870,jiang2026consumer} and carbon caps. Section \ref{sec5} provides a numerical case study to further explain the proposed carbon cap model and present different impacts of carbon costs and carbon caps on the market-clearing results. Finally, Section \ref{sec6} concludes the paper. To maintain a clear and self-contained presentation, all proofs are placed in the Appendix.

\section{Electricity Market Clearing with Consumer-based Carbon Caps}
\label{sec2}
Recent work in \cite{JIANG2025101870, jiang2026consumer} designed a new model for carbon-aware electricity market clearing, which incorporates consumer-based carbon costs and a carbon-allocation mechanism. This model provides a new tool for consumers to express their carbon preferences through submitting carbon costs in \$/tCO$_2$ to the electricity market. These carbon costs quantify how much more a consumer is willing to pay for electricity with lower emissions. In this paper, based on the same \emph{carbon allocation mechanism}, we investigate a different perspective for expressing carbon preferences by introducing \emph{consumer-defined carbon caps} in tCO$_2$/MWh, which limit the average carbon emissions a consumer is willing to accept per unit of power consumed. In this section, we first introduce the carbon cap model in a single centralized formulation. We then derive its equivalent equilibrium formulation. 

\subsection{Single Optimization Problem}
We consider an electric power network with the set of buses, consumers, transmission lines, and generators denoted by $\mathcal{N}$, $\mathcal{D}$, $\mathcal{L}$ and $\mathcal{G}$, respectively. Let $\mathcal{G}_i\subset \mathcal{G}$ and $\mathcal{D}_i\subset \mathcal{D}$ be the subset of generators and loads connected to bus $i$, and $(i,j)\in\mathcal{L}$ denote the transmission line from bus $i$ to bus $j$. 
For notational clarity, we use subscripts $G$ and $D$ to differentiate variables or parameters for generators and consumers. Prior to the market clearing, each generator $g\in \mathcal{G}$ submits its generation cost $c_{G,g}$[\$/MWh], maximum and minimum generation capacities $P_{G,g}^{\max}$[MW] and $P_{G,g}^{\min}$[MW] and emission factor $e_{G,g}$[tCO$_2$/MWh]. Each consumer $d\in \mathcal{D}$ submits its maximum and minimum demand $P_{D,d}^{\max}$[MW], and $P_{D,d}^{\min}$[MW] and the bid for electricity consumption $u_{D,d}$[\$/MWh], reflecting the utility (or revenue) derived from consuming electricity. 

Consumers also submit their carbon caps $\overline{Q}_{D,d}$ [tCO$_2$/MWh], which represent the maximum carbon intensity that a consumer is willing to accept per unit of electricity consumed. Consumers who are willing to consume electricity only if renewable energy is available may choose a near-zero carbon cap. If they want to avoid coal power, they can set a cap that is below the emission factor of coal (though their electricity supply could still be a combination of high-emitting coal and low-emitting renewable generation, as only the average emission level is limited). Carbon-agnostic consumers can express their indifference to carbon emissions by submitting a carbon cap that is higher than the emission factor of the highest-emitting generator in the system. 


Once bids for generation, consumption, and carbon cap are known, the ISO solves problem (\ref{eq1coo}). This problem is a modified version of the DC optimal power flow (DCOPF) problem, where we model the carbon allocation mechanism through a set of additional constraints that assign generated power (and associated emissions) from generators to loads, and set carbon cap constraints for each consumer. The problem is as follows:
\begin{subequations}
    \label{eq1coo}
    \begin{align}
    ~~&\max_{P_G, P_D, \theta, \pi}u_D^\intercal P_D &&\!\!\!\!\!\!\!\!\! \!\!\!\!\!\!\!\!\!\!\!\!\!\!\!\!\!\!\!\!\!\!\!\!\!\!\!\!\!\!\!\!\!\!\!\!\!\!-c_G^\intercal P_G\notag\\
    \text{s.t.~~}
    & \sum_{d\in \mathcal{D}_i}P_{D,d}+\sum_{j:(i,j)\in \mathcal{L}}\beta_{ij}(\theta_i&&\!\!\!\!\!\!\!\!\!\!\!\!\!\!\!\!\!\!\!-\theta_j)=\sum_{g\in \mathcal{G}_i}P_{G,g},\notag\\
    &\qquad\qquad\qquad\qquad\qquad &&\!\!\!\!\!\!\!\!\!\!\!\!\!\!\!\!\!\!\!\forall i \in \mathcal{N}, \label{eq1coa}\quad\ ~~:~\lambda_{P,i}\\
    &\beta_{ij}(\theta_i-\theta_j)\leq F_{ij}^{\rm{lim}},\quad&&\!\!\!\!\!\!\!\!\!\!\!\!\!\!\!\!\!\!\!\forall (i,j)\in \mathcal{L}, \ :~\overline{\eta}_{L,ij}\label{eq1cob}\\ 
    &\beta_{ij}(\theta_i-\theta_j)\ge -F_{ij}^{\rm{lim}},\ &&\!\!\!\!\!\!\!\!\!\!\!\!\!\!\!\!\!\!\forall (i,j)\in \mathcal{L},\ :~ \underline{\eta}_{L,ij}\label{eq1coblim}\\
    &P_{G,g}^{\min}\leq P_{G,g}\leq P_{G,g}^{\max}, \quad&&\!\!\!\!\!\!\!\!\!\!\!\!\!\!\!\!\!\!\forall g \in \mathcal{G},\label{eq1oc}:~\overline{\eta}_{G,g}, \underline{\eta}_{G,g}\\
    &P_{D,d}^{\min}\leq P_{D,d}\leq P_{D,d}^{\max},\quad&&\!\!\!\!\!\!\!\!\!\!\!\!\!\!\!\!\!\forall d \in \mathcal{D}, \label{eq1od}:\overline{\eta}_{D,d}, \underline{\eta}_{D,d}\\
    &\theta_{\rm{ref}} = 0, &&\!\!\!\!\!\!\!\!\!\!\!\label{eq1coe}\\
    & \sum_{d\in \mathcal{D}}\pi_{g,d} = P_{G,g},\ &&\!\!\!\!\!\!\!\!\!\!\!\!\!\!\!\!\!\forall g \in \mathcal{G},\ :~\lambda_{G,g}  \label{eq1cof}\\
    & \sum_{g\in\mathcal{G}}\pi_{g,d} = P_{D,d},\ &&\!\!\!\!\!\!\!\!\!\!\!\!\!\!\!\!\!\forall d \in \mathcal{D},\ :~\lambda_{D,d}\label{eq1cog}\\
    & \sum_{g\in\mathcal{G}}e_{G,g}\pi_{g,d} \le&&\!\!\!\!\!\!\!\!\!\!\!\!\!\!\!\!\!\!\!\!\!\!\!\!\!\!\!\!\!\!\!\!\!\!\!\!\!\!\!\!\!\!\!\!\!\!\!\!\!\!\sum_{g\in \mathcal{G}}\pi_{g,d}\overline{Q}_{D,d},\forall d \in \mathcal{D}, \ ~:~\lambda_{Q,d}\label{eq1cho}\\
    & \pi_{g,d}\geq 0,\ &&\!\!\!\!\!\!\!\!\!\!\!\!\!\!\!\!\!\forall g \in \mathcal{G}, \ \forall d \in \mathcal{D} \label{eq1cooi}.
\end{align}
\end{subequations}
Here, the objective function is to maximize social welfare, just as in the standard DCOPF. The optimization variables are the generation dispatch $P_G = \{P_{G,g}: g \in \mathcal{G}\}$, the voltage angle $\theta = \{\theta_i: i\in \mathcal{N}\}$, the flexible load $P_D = \{P_{D,d}:d \in \mathcal{D}\}$, and the generation-load allocation matrix $\pi=\{\pi_{g,d}:g \in \mathcal{G}, d \in \mathcal{D}\}$ reflecting the amount of power assigned from each generator to each load. The variables $\lambda_{P,i}, \overline{\eta}_{L,ij}, \underline{\eta}_{L,ij}, \overline{\eta}_{G,g}, \underline{\eta}_{G,g}, \overline{\eta}_{D,d}, \underline{\eta}_{D,d}, \lambda_{G,g}, \lambda_{D,d}, \lambda_{Q,d}$ after the colon at each constraint represent dual variables (or Lagrange multipliers) for corresponding constraints. The constraints consist of two parts, which are described as follows.

\emph{Standard DCOPF Constraints}: The constraints (\ref{eq1coa})-(\ref{eq1coe}) are similar to those of the standard DCOPF.
Constraint (\ref{eq1coa}) ensures that nodal power balance constraints are met, with $\beta_{ij}\in \mathbb{R}$ denoting the susceptance value of the transmission line $(i,j)$ from bus $i$ to bus $j$. Constraints (\ref{eq1cob}) and (\ref{eq1coblim}) are the transmission line limits, where $F_{ij}^{\rm{lim}}$ represents the transmission capacity, which we assume is the same in both directions. Constraints (\ref{eq1oc}) and (\ref{eq1od}) enforce the limits on generation capacity and demand flexibility, while constraint (\ref{eq1coe}) sets the voltage angle at the reference bus to zero.

\emph{Carbon Allocation and Carbon Cap Constraints}:
The constraints (\ref{eq1cof}), (\ref{eq1cog}), and (\ref{eq1cooi}) 
assign the power from each generator $g$ to each load $d$, represented by the power allocation variable $\pi_{g,d}$. 
Constraint (\ref{eq1cof}) ensures that the total amount of power allocated from the generator $g$ to all the loads $d\in \mathcal{D}$ equals the actual power dispatched from this generator, while (\ref{eq1cog}) enforces that the sum of power allocated to a given load is equal to its total power consumption. Constraint (\ref{eq1cooi}) ensures that all allocations are non-negative, which guarantees that all loads will have non-negative emissions assuming non-negative generator emission factors. Constraint (\ref{eq1cho}) then ensures that each consumer’s total emissions, calculated based on the emission factors and the power obtained from different generators, do not exceed their carbon allowance, which is determined by the product of their carbon cap and electricity consumption. In constraint (\ref{eq1cho}), we intentionally use $\sum_{g\in \mathcal{G}}\pi_{g,d}$ instead of directly employing $P_{D,d}$. Although the two are equivalent by constraint (\ref{eq1cog}), our choice of the summation form is structurally motivated. Specifically, it aligns the carbon-adjusted prices faced by consumers with the carbon cost formulation in \cite{jiang2026consumer}. This consistency, in turn, greatly facilitates the proof of the order relationship for consumer-side carbon adjustments presented in Section \ref{sec3}.

{\blue \textbf{Remark 1}: Note that the carbon-aware market clearing is designed around the principle that the generation dispatch and power flow constraints (\ref{eq1coa})--(\ref{eq1coe}) (which limit where and how much power can be generated, transmitted, and consumed) reflect the grid physics, while the carbon allocation constraints (\ref{eq1cof})--(\ref{eq1cooi}) (which decide which power is “assigned" to each customer) reflect which customers get to claim that low-carbon power is theirs. 
} 

\textbf{Remark 2}: If consumers with $P_{D,d}^{\min}>0$ submit sufficiently strict carbon caps, the carbon cap constraint \eqref{eq1cho} may be violated, potentially rendering the problem infeasible. To mitigate this potential infeasibility, it may be necessary to impose additional limits on the carbon cap values submitted by consumers. One possible approach is that if consumers' carbon caps fall below a predefined threshold, their minimum loads $P_{D,d}^{\min}$ are set to zero. This implies that carbon-sensitive consumers are willing to accept load shedding in extreme cases to preserve the feasibility of the problem.

\subsection{Equivalent Equilibrium Formulation}
\label{sec3-B}
In Problem (\ref{eq1coo}), when constraints \eqref{eq1cho} are non-binding for all consumers, meaning that sufficiently high carbon caps are submitted (e.g., $\overline{Q}_{D,d}\ge \max\{e_{G,g}:g\in \mathcal{G}\}$), it naturally reduces to the standard DCOPF problem. Conversely, when there exist binding carbon cap constraints, the centralized, system‑level formulation no longer transparently reveals how these caps affect market-clearing results. That is, the binding caps drive generation dispatch away from standard DCOPF benchmarks that minimize cost or maximize social welfare, yet how they change dispatch results and how these changes impact generator profits and consumer payments remain unclear.

To enable analysis of these aspects, we 
reformulate the centralized model into an equivalent equilibrium formulation under a price-taking assumption (no strategic bidding or market power). Specifically, we first describe the optimality conditions of Problem (\ref{eq1coo}). We then assign all these optimality conditions to different market actors, and, for each market actor, we derive a corresponding
primal problem. The equivalent equilibrium formulation includes profit maximization problems of generators, consumers, and transmission owners; the price-setting problem of the system operator; and a feasibility problem solved by a carbon manager, who allocates power (and associated emissions) from generators to loads. Since we used the optimality conditions of problem \eqref{eq1coo} to derive the equilibrium formulation, the two formulations of problem \eqref{eq1coo} are equivalent and thus have the same optimal solutions. We relegate the detailed derivation for the equilibrium formulation to Appendix \ref{appendix1} and present the resulting formulation as follows.

\textit{Generators}: Given $\lambda_P$ calculated from the price setter problem and $\lambda_{G}$ from the carbon manager problem, each generator maximizes its profits by determining the generation output $P_G$:
\setlength{\abovedisplayskip}{4pt}
\setlength{\belowdisplayskip}{4pt}
\begin{subequations}
    \label{carbonbotheg}
    \begin{align}
    \max_{P_{G,g}} ~~ &(\lambda_{P,i:g\in\mathcal{G}_i}+\lambda_{G,g}-c_{G,g})\cdot P_{G,g} \label{carbonbothega}\\
    \text{s.t.~~}  &P_{G,g}^{\min}\leq P_{G,g}\leq P_{G,g}^{\max}.\label{carbonbothegb}
\end{align}
\end{subequations}

\textit{Consumers}: Given $\lambda_P$ calculated from the price setter problem and $\lambda_{D}$ from the carbon manager problem, each consumer maximizes their utility by determining their electricity consumption $P_D$:
\setlength{\abovedisplayskip}{4pt}
\setlength{\belowdisplayskip}{4pt}
 \begin{subequations}
     \label{carbonbothed}
     \begin{align}
    \max_{P_{D,d}} ~~&(u_{D,d}-(\lambda_{P,i: d\in \mathcal{D}_i}-\lambda_{D,d}))\cdot P_{D,d} \label{carbonbotheda1}\\
    \text{s.t.~~} &P_{D,d}^{\min}\leq P_{D,d}\leq P_{D,d}^{\max}.\label{carbonbotheda}
\end{align}
 \end{subequations}

\textit{Transmission owner}: Given $\lambda_P$ calculated from the price setter problem, transmission owners maximize their profit by buying power at one bus and selling it back at another:
\setlength{\abovedisplayskip}{4pt}
\setlength{\belowdisplayskip}{4pt}
\begin{align}
    \max_{\theta}\ ~~&\sum_{(i,j)\in \mathcal{L}}(\lambda_{P,j}-\lambda_{P,i})\beta_{ij}(\theta_i-\theta_j)\label{carbonbothtr}\\
    \text{s.t.~~}  & {\rm Constraints}\text{ } \eqref{eq1cob}-\eqref{eq1coblim}, \text{ } \eqref{eq1coe}.\notag
\end{align}
Note that the optimization problem for the transmission owner is introduced solely for theoretical analysis. In practice, once $P_G$ and $P_D$ are determined, $\theta$ is governed by physical power laws.

\textit{Price setter}: The ISO solves the price setter problem to enforce the nodal power balance constraint for each bus $i\in \mathcal{N}$. This problem can be represented as the complementarity constraint (\ref{eq1coa}) as follows:
\setlength{\abovedisplayskip}{4pt}
\setlength{\belowdisplayskip}{4pt}
$$
 \label{carbonbothtrps}
     \sum_{d\in \mathcal{D}_i}\!\!P_{D,d}+\!\!\!\!\!\!\sum_{j:(i,j)\in \mathcal{L}}\!\!\!\!\!\beta_{ij}(\theta_i-\theta_j)=\sum_{g\in \mathcal{G}_i}\!\!P_{G,g} \qquad :~\lambda_{P,i}.   
$$
In this problem, $P_{G,g}$, $P_{D,d}$, and $\theta$ are input parameters arising from the generator, consumer, and transmission owner problems, respectively, while $\lambda_{P,i}$ is a variable.

\textit{Carbon manager}: The carbon manager coordinates the carbon allocation process by distributing power (and associated emissions) from generators to consumers subject to carbon cap constraints. The resulting feasibility problem is expressed as follows:
\begin{subequations}
      \label{carbonbothcalo}
      \begin{align}
    \max_{\pi} ~~&{\rm Constant}&&\!\!\!\!\!\!\!\!\!\!\!\label{carbonbothcaloobj}\\
    \text{s.t.~~}  
    & \sum_{d\in \mathcal{D}}\pi_{g,d} = P_{G,g},\ &&\quad \forall g \in \mathcal{G},\ :~\lambda_{G,g}  \label{carbonbothcaloa}\\
    & \sum_{g\in\mathcal{G}}\pi_{g,d} = P_{D,d},\ &&\quad \forall d \in \mathcal{D},\ :~\lambda_{D,d}\label{carbonbothcalob}\\
    & \sum_{g\in\mathcal{G}}e_{G,g}\pi_{g,d} \le&&\!\!\!\!\!\!\!\!\!\!\!\!\!\!\!\!\!\!\!\!\!\!\!\!\!\!\! \sum_{g\in \mathcal{G}}\pi_{g,d}\overline{Q}_{D,d}, \forall d \in \mathcal{D},\ ~:~\lambda_{Q,d} \label{carbonbothcaloc}\\
    & \pi_{g,d}\geq 0,\ &&\quad \forall g \in \mathcal{G}, \ \forall d \in \mathcal{D} \label{carbonbothcalod}.
\end{align}
\end{subequations}
In this problem, the dual variables $\lambda_{G,g}$ and $\lambda_{D,d}$ for constraints (\ref{carbonbothcaloa}) and (\ref{carbonbothcalob}) become inputs to the generator and consumer optimization problems, respectively. We want to highlight that the dual variables $\lambda_{Q,d}$ associated with the carbon cap constraints \eqref{carbonbothcaloc} do not explicitly enter the consumers' optimization problems \eqref{carbonbothed}, and thus do not directly influence consumer decision-making; rather, they affect $\lambda_{D,d}$ implicitly, as we will discuss further in Section \ref{sec423}. By the complementary slackness condition for \(\pi_{g,d}\), \(\lambda_{Q,d}=0\) when constraint \eqref{carbonbothcaloc} is non-binding.

An important conclusion of the carbon manager problem is that for a given generation and load dispatch $P_G, P_D$, the lowest-emitting generation will be allocated to consumers with the highest $\lambda_{Q,d}$. The proof can be found in Appendix \ref{appendixcacp}.

\subsection{Carbon-Adjusted Prices and Carbon Adjustments for Generators}
\label{sec23}
Within the equilibrium formulation, the consumer-based carbon caps and the carbon allocation mechanism influence generator and consumer behavior via carbon-adjusted prices, defined as follows.
\setlength{\abovedisplayskip}{2pt}
\setlength{\belowdisplayskip}{2pt}
\begin{definition}[Carbon-Adjusted Prices \cite{jiang2026consumer}]
    The carbon-adjusted prices are defined as
    \begin{align}
        &\lambda_{P,i:g\in \mathcal{G}_i}+\lambda_{G,g} \quad\text{for generators $g\in\mathcal{G}$,} \notag \\
        &\lambda_{P,i:d\in \mathcal{D}_i}-\lambda_{D,d} \quad\text{for consumers $d\in\mathcal{D}$,} \notag 
    \end{align}
where $\lambda_{G,g}$ and $\lambda_{D,d}$ are carbon adjustments for generators and consumers, respectively.
\end{definition}

Note that the optimal dual variables $\lambda_{P},~\lambda_{G}$ and $\lambda_{D}$ exhibit non-uniqueness since shifting them by any amount $d\lambda\in \mathbb{R}$ produces a new set of optimal dual solutions,
\begin{subequations}
\label{eqms}\begin{align}&\tilde{\lambda}_{P,i}=\lambda_{P,i}+d\lambda,\label{eq9a}\\
    &\tilde{\lambda}_{G,g} = \lambda_{G,g} - d\lambda,\\
    &\tilde{\lambda}_{D,d} = \lambda_{D,d} + d\lambda,
    \end{align}
\end{subequations}
which is because the combinations of $\lambda_{P},~\lambda_{G,g}$ and $\lambda_{D,d}$ in the dual problem \eqref{carbonbothdualp}, and in the objectives of problems \eqref{carbonbotheg}, \eqref{carbonbothed}, and \eqref{carbonbothtr} lead to cancellations of $d\lambda$.

We can prove that the ordering of carbon adjustments for generators is related to their carbon emission factors: Generators with lower carbon emission intensities $e_{G,g}$ are awarded higher carbon adjustments.
This relationship is summarized in Theorem \ref{theoremodv}. The analytical proofs parallel those established in \cite{jiang2026consumer} and are provided in Appendix \ref{appendix2}.
\begin{theorem}[Ordering of Carbon Adjustments for Generators]
\label{theoremodv}
For a set of generators $\mathcal{G}$ with positive cleared generation and increasing emission factors $e_{G,(1)} \leq e_{G,(2)} \leq \cdots \leq e_{G,(|\mathcal{G}|)}$, the corresponding generator carbon-adjustments will be decreasing,
$$ \lambda_{G,(1)}\geq\lambda_{G,(2)}\geq\cdots \geq\lambda_{G,(|\mathcal{G}|)}. $$
\end{theorem}

\section{Ordering of Carbon Adjustments for Consumers}
\label{sec3}
We have established the relationship between carbon emission factors $e_{G}$ and carbon adjustments for generators $\lambda_{G}$ in Theorem \ref{theoremodv}. Next, we investigate how the carbon caps $\overline{Q}_D$ impact consumers' carbon adjustments $\lambda_{D}$. 
Our result in Theorem \ref{theoremodv4} indicates that consumers with a stricter (lower) carbon cap $\overline{Q}_{D,d}$, whether or not their carbon cap constraint is binding, have a lower carbon adjustment and thus pay relatively higher carbon-adjusted prices for their (greener) electricity.


\begin{theorem}[Ordering of Carbon Adjustments for Consumers]
\label{theoremodv4}
For a set of consumers $\mathcal{D}$ with increasing carbon caps $\overline{Q}_{D,(1)} \leq \overline{Q}_{D,(2)} \leq \cdots \leq \overline{Q}_{D,(|\mathcal{D}|)}$, the corresponding consumer carbon-adjustments will be increasing,
$$ \lambda_{D,(1)}\leq\lambda_{D,(2)}\leq\cdots \leq\lambda_{D,(|\mathcal{D}|)}. $$
\end{theorem}



This conclusion on carbon caps has a counterpart in the carbon cost model \cite[Theorem IV.2]{jiang2026consumer}: For a set of consumers $\mathcal{D}$ with decreasing carbon costs $c_{D,(1)}\geq c_{D,(2)}\geq \cdots \geq c_{D,(|\mathcal{D}|)}$, 
the corresponding consumer carbon-adjustments will be increasing, 
$$ \lambda_{D,(1)}\leq\lambda_{D,(2)}\leq \cdots \leq \lambda_{D,(|\mathcal{D}|)}. $$ 

These two theorems establish a qualitative correspondence between carbon costs and carbon caps with respect to their effects on the ordering of carbon adjustments for consumers. That is, submitting a lower (resp. higher) carbon cap yields similar carbon adjustments to those obtained by submitting a higher (resp. lower) carbon cost. Note, however, that these results do not establish a quantitative correspondence, e.g., how consumers should choose their carbon costs and carbon caps so that the two represent the same carbon preferences. We provide a numerical exploration in Section \ref{sec52}, where the same carbon preference means that each consumer gets the same carbon emission intensity per unit of power consumed in two models. More quantitative investigation is beyond the scope of this paper and will constitute a major direction for future work.

We emphasize that a key contribution of this paper is that the proof of Theorem \ref{theoremodv4} is more involved than its counterpart in the carbon cost model. {\blue In the carbon cost model, the ordering of carbon adjustments across consumers can be established through a pairwise comparison. Specifically, considering two consumers with different carbon costs and a generator $g$ that serves at least one of them, the ordering of their carbon adjustments can be established by jointly examining the complementary slackness conditions associated with $\pi_{g,d}$ for the two consumers. In the carbon cap model, however, this pairwise argument is no longer sufficient. The carbon cap constraints in (\ref{eq1cho}) introduce additional consumer-specific dual variables, $\lambda_{Q,d}$, into the relevant optimality conditions. As a result, the ordering of carbon adjustments can no longer be established by considering a single generator that serves at least one of the two consumers. We therefore adopt a system-level argument by aggregating the complementary slackness conditions associated with $\pi_{g,d}$ over all generators and using the resulting system-wide relationships to establish the ordering of carbon adjustments.}
Detailed derivations are in provided in Appendix \ref{appendixtheocap}.


\section{Carbon Cap vs. Carbon Cost}
\label{sec4}
Both our carbon cap model and the previously developed carbon cost model integrate carbon allocation mechanisms directly into electricity market clearing, which establishes a transparent, equitable, and high-resolution framework for spatiotemporal carbon accounting. As demonstrated by their equivalent equilibrium formulations, both models incentivize carbon reductions through generation redispatch and load reduction, guided by carbon-adjusted prices. At the same time, these carbon-adjusted prices guarantee that the resulting market outcomes preserve the same desirable properties as standard locational marginal pricing markets, i.e., revenue adequacy and individual rationality\footnote{The formal proofs for the carbon cap model are provided in Appendix \ref{appendix3}, while those for the carbon cost model can be found in Section V of \cite{jiang2026consumer}.}.

The behavior of both models simplifies under two specific carbon preference combinations. When all consumers are carbon‑agnostic, both models degenerate to the standard market model, either by setting all carbon costs to zero in the carbon cost model or by raising caps high enough, e.g., above $\max\{e_{G,g}:g\in \mathcal{G}\}$ in the carbon cap model. 
In contrast, when consumers share identical carbon preferences, both models are equivalent to incorporating carbon considerations solely on the generation side. More specifically, for the carbon cap model, with $\overline{Q}_{D,d} = Q$ for all $d$, summing constraint (\ref{eq1cho}) over $d$ and substituting $\sum_{d\in \mathcal{D}}\pi_{g,d}$ with constraint \eqref{eq1cof}, we get  
\begin{equation}
    \sum_{g\in \mathcal{G}}e_{G,g}P_{G,g}\le \sum_{g\in \mathcal{G}}P_{G,g}Q.
\end{equation}
This means that when all carbon caps are the same, the carbon cap model reduces to imposing a uniform carbon cap on the total generation.
Likewise, when all submitted carbon costs are identical, the carbon cost model reduces to imposing a uniform carbon tax on generation; further details are discussed in Section VI of \cite{jiang2026consumer}. Note that, unlike generation-side carbon policies whose carbon incentives are typically specified exogenously to market clearing, the carbon cap and carbon cost models generate carbon-related price signals endogenously through the market-clearing process. These signals therefore adapt to changing system conditions, such as demand fluctuations, fuel prices, and the generation mix.

Although these two models share closely aligned properties, they differ in how carbon-related payments are distributed among market participants. An intuitive observation is that the carbon cap model bounds a consumer's \emph{average emission intensity} via hard constraints, whereas the carbon cost model penalizes their \emph{total allocated emissions} directly in the objective function. In what follows, we further examine how they differ in shaping consumers' carbon payment distributions.

\subsection{System-level Consumers' Carbon Payment Distributions}
\label{sec4-2}



From revenue adequacy (see Proposition \ref{prop:revenue} in Appendix \ref{appendix3} and Proposition V.1 in \cite{jiang2026consumer}) the financial flow is separated into two parts: standard electricity payment and carbon payment. The standard electricity payment is characterized by, 
\setlength{\abovedisplayskip}{4pt}
\setlength{\belowdisplayskip}{4pt}
 \begin{align}
        &\sum_{d\in \mathcal{D}}\lambda_{P,i:d\in \mathcal{D}_i}P_{D,d}-\sum_{g\in \mathcal{G}}\lambda_{P,i:g\in \mathcal{G}_i}P_{G,g} \notag\\
        &\qquad+\sum_{i\in \mathcal{N}}\lambda_{P,i}\sum_{j:(i,j)\in \mathcal{L}}\beta_{ij}(\theta_i-\theta_j)=0,
    \end{align}
whereas the carbon payment in two models is characterized as follows:
\setlength{\abovedisplayskip}{4pt}
\setlength{\belowdisplayskip}{4pt}
\begin{equation}
\sum_{g\in \mathcal{G}}\lambda_{G,g}^{cap}P^{cap}_{G,g}= -\sum_{d\in \mathcal{D}}\lambda^{cap}_{D,d}P^{cap}_{D,d}.\label{eq23-m}
\end{equation}
\setlength{\abovedisplayskip}{4pt}
\setlength{\belowdisplayskip}{4pt}
\begin{equation}
\sum_{g\in \mathcal{G}}\lambda^{cost}_{G,g}P^{cost}_{G,g} = -\sum_{d\in \mathcal{D}}\lambda^{cost}_{D,d}P^{cost}_{D,d}-\sum_{d\in \mathcal{D}}c_{D,d}E_{D,d},\label{eqcarboncostra}
\end{equation}
where superscripts "cap" and "cost" are used to differentiate solutions from two models; $c_{D,d}$ and $E_{D,d}$ represent the carbon cost submitted by consumer $d$ and the carbon emission for consumer $d$ in the carbon cost model. As shown in Eqs. (\ref{eq23-m}) and (\ref{eqcarboncostra}), the two models differ in how consumers' carbon payments are allocated. In the carbon cap model, all consumers' carbon payments are passed on to the generators.
By contrast, in the carbon cost model, consumers bear an additional carbon cost, i.e., $\sum_{d\in \mathcal{D}}c_{D,d}E_{D,d}$, paid to the system, offering a new channel for revenue recycling (e.g., rebates to consumers, investments in renewables, or deficit reduction).


\subsection{Individual-level Decomposition of Carbon Adjustments}
\label{sec423}
To gain deeper insights into consumer-to-generator settlement mechanisms under the two models, we examine the relationship between generator carbon adjustment $\lambda_{G,g}$ and consumer carbon adjustment $\lambda_{D,d}$.

We start with the analysis for the carbon cap model. The dual constraints \eqref{carbonbothdualps5} require that
\begin{equation}
    -\lambda_{G,g}-\lambda_{D ,d}+\lambda_{Q,d}(\overline{Q}_{D,d}-e_{G,g})\le0,\label{ineq-cond}
\end{equation} 
for all generator-consumer pairs $(g,d)~\in\mathcal{G}\times\mathcal{D}$.
For any generator-consumer pair with a non-zero power allocation $\pi_{g,d}>0$, the complementary slackness condition \eqref{c5} requires 
\begin{equation}-\lambda_{G,g}-\lambda_{D ,d}+\lambda_{Q,d}(\overline{Q}_{D,d}-e_{G,g})=0.\label{eq-cond}
\end{equation}
From \eqref{eq-cond}, we get
\begin{equation}\lambda_{G,g}=-\lambda_{D ,d}+\lambda_{Q,d}(\overline{Q}_{D,d}-e_{G,g}).\label{eq-cond_g}
\end{equation} 
Eq. \eqref{eq-cond_g} explicitly derives the difference between consumer and generator carbon adjustments, which is characterized by $\lambda_{Q,d}(\overline{Q}_{D,d}-e_{G,g})$. Note that the carbon cap constraint operates analogously to a (upper) transmission line thermal limit, which creates a localized price gap when binding. Drawing a parallel to transmission congestion charges in standard market clearing, we introduce the concept of the \emph{carbon congestion fee} as follows:

\begin{definition}[Carbon Congestion Fee]
\label{theoremodv2}
The carbon congestion fee for the consumer $d$ served by generator $g$ or the generator $g$ serving power to consumer $d$,  
i.e. $\pi_{g,d}>0$, is defined as
$$ \mathcal{F}_{g,d} = \lambda_{Q,d}(\overline{Q}_{D,d}-e_{G,g}).$$
\end{definition}
The carbon congestion fee is only non-zero for consumers with binding carbon cap constraints. Specifically, if the carbon cap constraint (\ref{eq1cho}) for consumer $d$ is non-binding, the complementary slackness condition \eqref{carboncapcsc6} requires $\lambda_{Q,d}=0$, then the carbon congestion fee is zero. In contrast, if the constraint (\ref{eq1cho}) for consumer $d$ is binding, the carbon congestion fee will be positive for generators serving power to $d$ with lower $e_{G,g}$ than $\overline{Q}_{D,d}$, while negative for generators serving power to $d$ with higher $e_{G,g}$ than $\overline{Q}_{D,d}$.  

As a parallel to (\ref{eq-cond_g}), in the carbon cost model, $\lambda_{G,g}$ can be further decomposed as
\begin{equation}
  \lambda_{G,g} = -\lambda_{D,d}-c_{D,d}e_{G,g} \label{carboncostdlambda},  
\end{equation}
The similar "carbon congestion fee" in the carbon cost model is $c_{D,d}e_{G,g}$, which is always non-negative. 

Comparing (\ref{carboncostdlambda}) with (\ref{eq-cond_g}) reveals how the two models differ in terms of the unit carbon payments that generators receive from their "serving" consumers. In the carbon cap model, the unit payment depends on whether the consumer's carbon cap constraint is binding. Specifically, if the constraint is non‑binding, all generators serving this consumer get the same unit carbon payment. If the constraint is binding, however, generators with a carbon factor below $\overline{Q}_{D,d}$ serving power to consumer $d$ get a higher unit price than $-\lambda_{D,d}$, and generators with a higher factor than $\overline{Q}_{D,d}$ get a lower unit price than $-\lambda_{D,d}$. The magnitude of these deviations is determined by the sensitivity of consumer $d$'s carbon cap impact on the system, which is endogenously captured by $\lambda_{Q,d}$. In contrast, under the carbon cost model, all generators serving consumer $d$ get a lower unit price than $-\lambda_{D,d}$, regardless of their carbon factors. Moreover, the magnitude depends solely on the carbon cost $c_{D,d}$.

\subsection{Practical Examples}
The central idea of the carbon cap model and the carbon cost model is to provide consumers different tools to express their preferences for low-carbon power, depending on what is the most natural fit for their use case. To demonstrate how each of those choices may serve different kinds of consumers, we provide some practical examples of how consumers may choose to define those carbon costs or caps.

Some consumers are willing to consume electricity only if low-carbon energy is available. One example is hydrogen producers. In the United States, clean hydrogen production is awarded subsidies based on the level of lifecycle greenhouse gas emissions \cite{irs2025cleanhydrogen}. Usually, hydrogen producers that can show production below 0.45 kgCO$_2$ per kg of hydrogen receive the highest subsidy level. Clean hydrogen is primarily produced through electrolysis, meaning that the carbon intensity of the electricity supply is the main driver of whether a producer qualifies for a subsidy. Clean hydrogen producers can thus benefit from defining a carbon cap, which ensures that they receive the highest level of subsidy.


Some consumers use mechanisms such as carbon offsets or renewable energy certificates to balance their emissions or are subject to explicit carbon emission costs such as carbon taxes or carbon emission penalties from cap-and-trade schemes. For those consumers, carbon emissions are associated with concrete external expenses, which can be documented and used to define the carbon cost for bidding in the electricity market. A growing number of consumers are implementing or plan to implement \emph{internal carbon pricing} across their organizations and supply chains  \cite{CarbonPrice1, CarbonPrice2}, with practical guidance on how to define such a price found in \cite{CarbonPrice3}. This type of internal carbon cost is expressed in [\$/t$\rm{CO}_2$] and could readily be adopted by consumers for bidding in the electricity market. For some consumers, a carbon cost can be used to represent how much extra they are willing to pay for green electricity. For example, if a consumer is prepared to pay \$100/MWh for zero‑carbon electricity but only \$50/MWh for electricity that emits 1tCO$_2$/MWh, the implied carbon cost is \$50/tCO$_2$.

\section{Case Study}
\label{sec5}

We next provide a numerical case study to demonstrate our theoretical results and compare how carbon caps and carbon costs impact market-clearing results in different ways. The optimization problem is solved using Julia \cite{bezanson2017julia}.

\subsection{Impact of Carbon Caps on Market Clearing}
\subsubsection{A Simplified Three-bus Example}
\begin{figure}[b]
    \centering
    \includegraphics[width=0.95\linewidth]{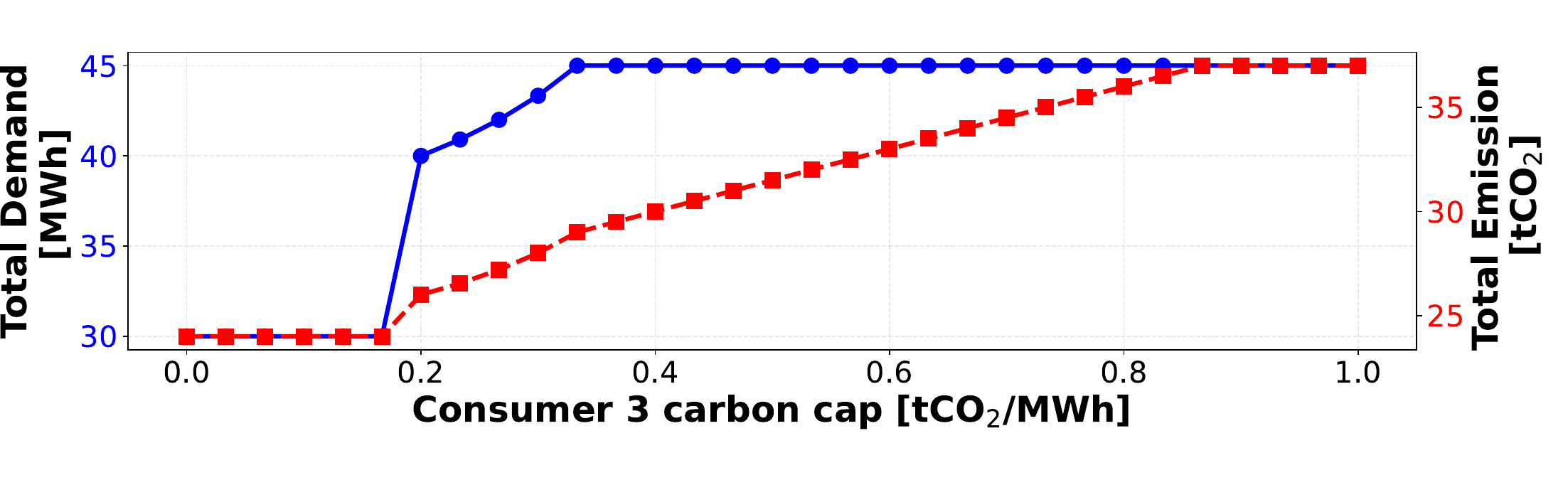}
    \caption{\small Total demand (blue) and total emissions (red) for different consumer 3 carbon caps $\overline{Q}_{D,3}$.}
    \label{fig:cap_demand_emission}
\end{figure}

\begin{figure}[htpb]
    \centering
    
    \begin{subfigure}{0.23\textwidth}
        \centering
        \includegraphics[width=\linewidth]{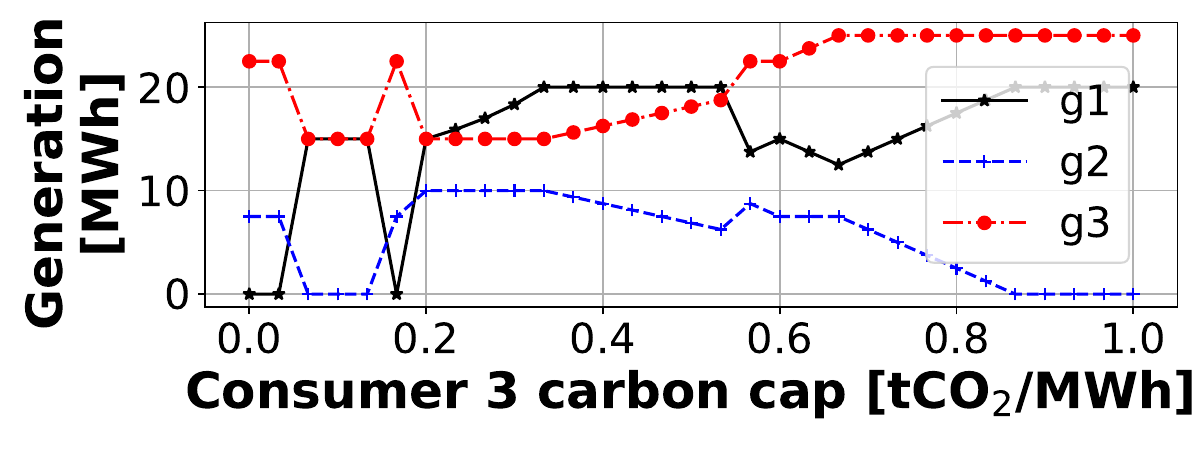}
        \caption{Generation.}
        \label{fig:cap_gen}
    \end{subfigure}
    \hfill
    \begin{subfigure}{0.23\textwidth}
        \centering
        \includegraphics[width=\linewidth]{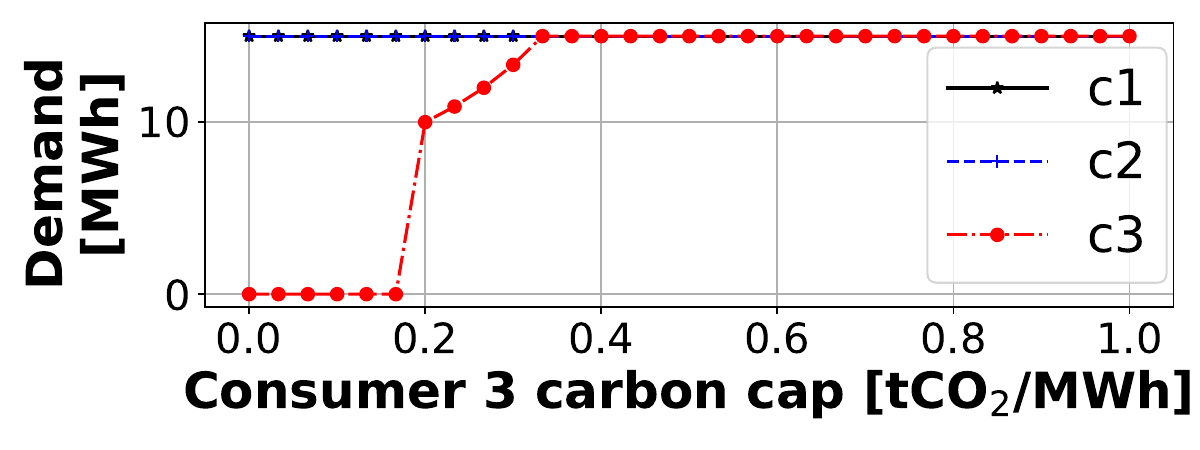}
        \caption{Demand.}
        \label{fig:cap_demand}
    \end{subfigure}
    \caption{\small Generation (left) and demand (right) dispatch for different consumer 3 carbon caps $\overline{Q}_{D,3}$.}
    \label{fig:capresults}
\end{figure}

\begin{figure}[htpb]
    \centering
    \begin{subfigure}{0.23\textwidth}
        \centering
        \includegraphics[width=\linewidth]{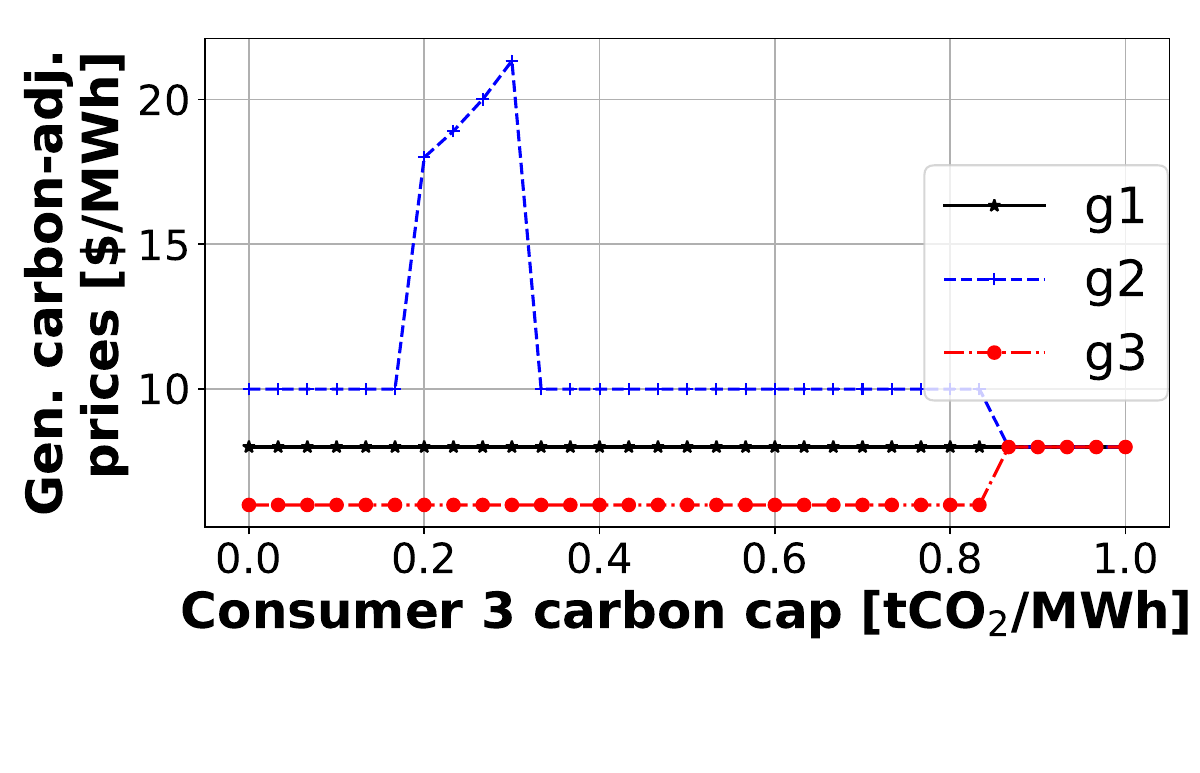}
        \caption{Generator prices.}
        \label{fig:cap_genp}
    \end{subfigure}
    \hfill
    \begin{subfigure}{0.23\textwidth}
        \centering
        \includegraphics[width=\linewidth]{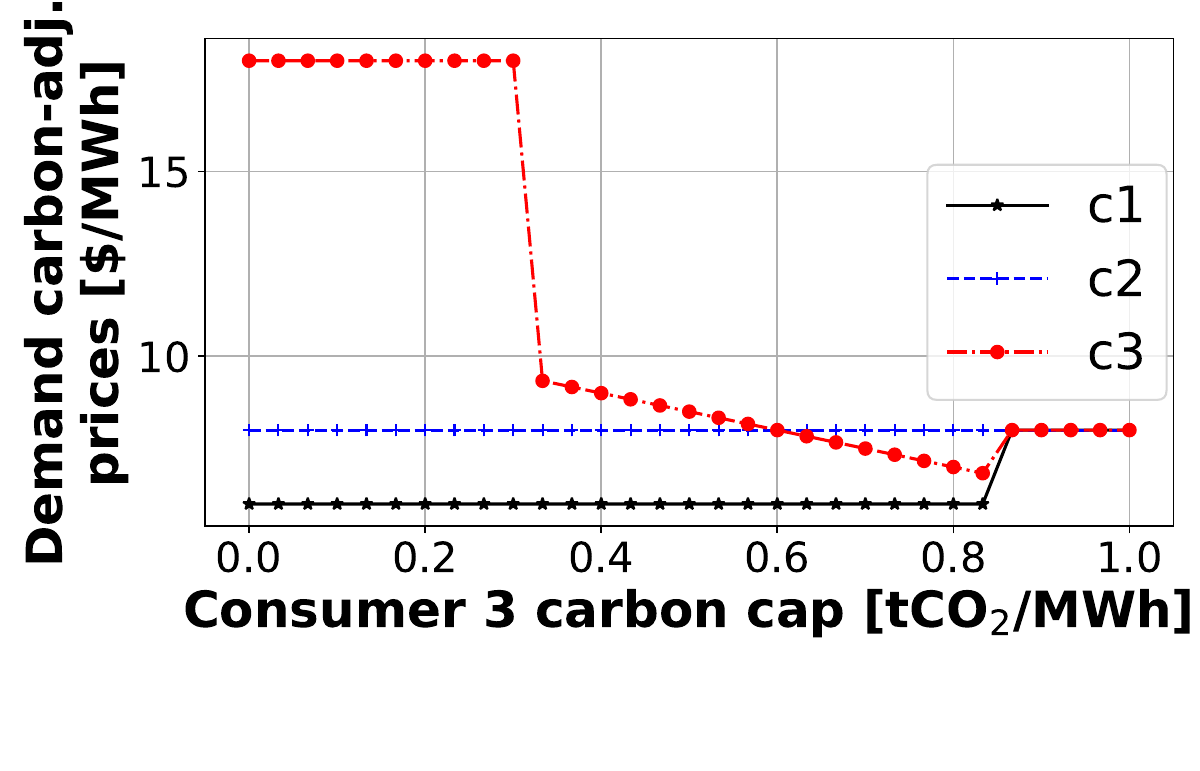}
        \caption{Consumer prices.}
        \label{fig:cap_load}
    \end{subfigure}
    \caption{\small Generator (left) and Consumer (right) carbon-adjusted prices for different consumer 3 carbon caps $\overline{Q}_{D,3}$.}
    \label{fig:capresults-prices}
\end{figure}

We first investigate how carbon caps impact market-clearing results using a simplified three-bus system, as a market clearing with similar carbon caps has not yet been investigated in the literature. This three-bus system has one generator and one consumer connected at each bus, adapted from Example 6.2.2 in \cite{gabriel2012complementarity}.
We define carbon emission factors $e_G$ such that generator 3, the cheapest generator, is also the most emission-intense. To highlight the impact of consumer carbon costs on results, we harmonize the load parameters to $P_{D}^{\min}=0$MW, $P_{D}^{\max}=15$MW and $u_D=\$18$/MWh for all loads. The system parameters are summarized in Table \ref{tab: 3-bus-params}. Note that, to more clearly highlight the impacts of introducing carbon caps in the electricity market clearing, we consider an uncongested system (without active transmission constraints) in this example, and we will analyze the congested case in the next subsection. We fix the carbon caps of consumers 1 and 2 to $\overline{Q}_{D,1}=1$~tCO$_2$/MWh (which is the maximum carbon emission factor in our three-bus system) and $\overline{Q}_{D,2}=0.6$~tCO$_2$/MWh, and vary the carbon cap of consumer 3 from $\overline{Q}_{D,3}\in[0,1]$~tCO$_2$/MWh. 
The results are shown in Figs. \ref{fig:cap_demand_emission},  \ref{fig:capresults}, and \ref{fig:capresults-prices}. 

\begin{table}[!b]
\footnotesize
    \centering
    \renewcommand{\arraystretch}{1.1}
    \setlength{\tabcolsep}{4pt}
    \caption{\small Three-bus system parameters.}
    \label{tab: 3-bus-params}
    \begin{tabular}{c|ccc|cccc}
        \hline
        \multirow{3}{*}{\textbf{Bus}} & \multicolumn{3}{c|}{\textbf{Consumers}} & \multicolumn{4}{c}{\textbf{Generators}} \\ \cline{2-8}
        & $\boldsymbol{P_{d}^{\rm{min}}}$ & $\boldsymbol{P_{d}^{\rm{max}}}$ & \textbf{$\boldsymbol{u_D}$} & $\boldsymbol{P_{g}^{\rm{min}}}$ & $\boldsymbol{P_{g}^{\rm{max}}}$ & \textbf{$\boldsymbol{c_G}$} &  \textbf{$\boldsymbol{e_G}$} \\
        & [MW] & [MW] & [\$/MWh] & [MW] & [MW] & [\$/MWh] & [tCO$_2$/MWh] \\
        \hline
        \textbf{1} & 0 & 15 & 18 & 0 & 20 & 8 & 0.6 \\
        \textbf{2} & 0 & 15 & 18 & 0 & 10 & 10 & 0.2 \\
        \textbf{3} & 0 & 15 & 18 & 0 & 25 & 6 & 1 \\
        \hline
    \end{tabular}
\end{table}

We first investigate the results for total demand (blue) and total emissions (red) shown in Fig. \ref{fig:cap_demand_emission}, as well as the generation and load dispatch results shown in Fig. \ref{fig:capresults} (a) and (b), respectively, when changing the carbon cap for consumer 3 from 0 to 1.
We observe that when $\overline{Q}_{D,3}<0.2$, consumer 3 does not consume any electricity. 
In this range, the carbon cap $\overline{Q}_{D,3}$ is smaller than the smallest generator carbon emission factor, causing the carbon cap constraint (\ref{eq1cho}) to be violated for any demand greater than zero. Within this range, the system exhibits multiple optimal generation dispatches that maximize social welfare while satisfying all carbon cap constraints. This degenerate solution space is visually characterized by the fluctuating trajectories illustrated in Fig. \ref{fig:capresults}(a) (when $\overline{Q}_{D,3}\le0.2$).
As the carbon cap increases from 0.2 to 0.33, consumer 3 demand increases slowly from 10MWh to the maximum 15MW, see the red line in Fig. \ref{fig:capresults}(b). This causes the total demand to increase from 40MWh to 45MWh and the total carbon emissions to increase from 32.3 to 35.8~tCO$_2$, as shown in Fig. \ref{fig:cap_demand_emission}. This demand increase is satisfied by generator 1, the generator with the second-lowest carbon intensity, because (renewable) generator 2 already reaches its maximum power output of 10 MWh.
For carbon caps in the range between $0.33<\overline{Q}_{D,3}\le 0.87$, the demand of all consumers remains constant. However, in Fig. \ref{fig:capresults} (a), we observe that as the carbon cap increases, generation shifts from low-carbon generators (blue line has lowest emissions) to high-carbon generators (red line). 
When $\overline{Q}_{D,3}>0.87$, the carbon cap is too loose to cause any impacts on market-clearing results. Thus, we observe that introducing a carbon cap model achieves carbon emission reductions both through generation redispatch and demand reduction. This echoes the results from \cite{jiang2026consumer}.

We next compare the carbon-adjusted prices for generators and loads. The results are shown in Fig. \ref{fig:capresults-prices}. 
From Fig. \ref{fig:capresults-prices} (a), 
 we observe that the generators with low carbon emission factors (blue line) get higher carbon-adjusted prices than generators with higher emission factors (red and black lines).  In Fig. \ref{fig:capresults-prices} (b), we observe that consumers with lower carbon caps have higher carbon-adjusted prices. Specifically, when consumer 3's carbon cap $\overline{Q}_{D,3}\le 0.6$, the carbon-adjusted price for consumer 3 (red line) is higher than the carbon-adjusted price for consumer 2 (blue line), whose carbon cap is 0.6tCO$_2$/MWh. In contrast, when $\overline{Q}_{D,3}> 0.6$, consumer 3 has a lower carbon-adjusted price than consumer 2. An intriguing behavioral shift occurs between $0.3$ and $0.33$. Although renewable generator 2 reaches its peak output of $10\,\text{MWh}$ under both caps, $\lambda_{Q,3}$ drops from 33.3 (at $\overline{Q}_{D,3}=0.3$) to 5 (at $\overline{Q}_{D,3}=0.33$). This underscores that the carbon constraint for consumer 3 is significantly more sensitive to marginal perturbations at the stricter cap. As a result, consumer 3 faces a deeper carbon adjustment of $\lambda_{D,3}=-18$ at $\overline{Q}_{D,3}=0.3$ versus $\lambda_{D,3}=-9.3$ at $\overline{Q}_{D,3}=0.33$. At $\overline{Q}_{D,3}=0.3$, consumer 2’s constraint also binds ($\lambda_{Q,2}=33.3$ and $\lambda_{D,2}=-8$). This joint binding status may be driven by the fact that at least one generator satisfies $e_{G,g}\ge \overline{Q}_{D,3}$ and $\pi_{g,3}>0$, which holds true here as generator 1 dispatches $3.33\,\text{MWh}$ to consumer 3.  
 Finally, when $\overline{Q}_{D,3}> 0.87$, the prices for all consumers are the same because there is no binding carbon constraint.
 This reduces our carbon cap model to the standard DCOPF model, which only gives the dispatch results maximizing the social welfare without considering carbon emissions.
\begin{figure}[!b]
    \centering
    \begin{minipage}{0.23\textwidth}
        \centering
        \includegraphics[width=\textwidth]{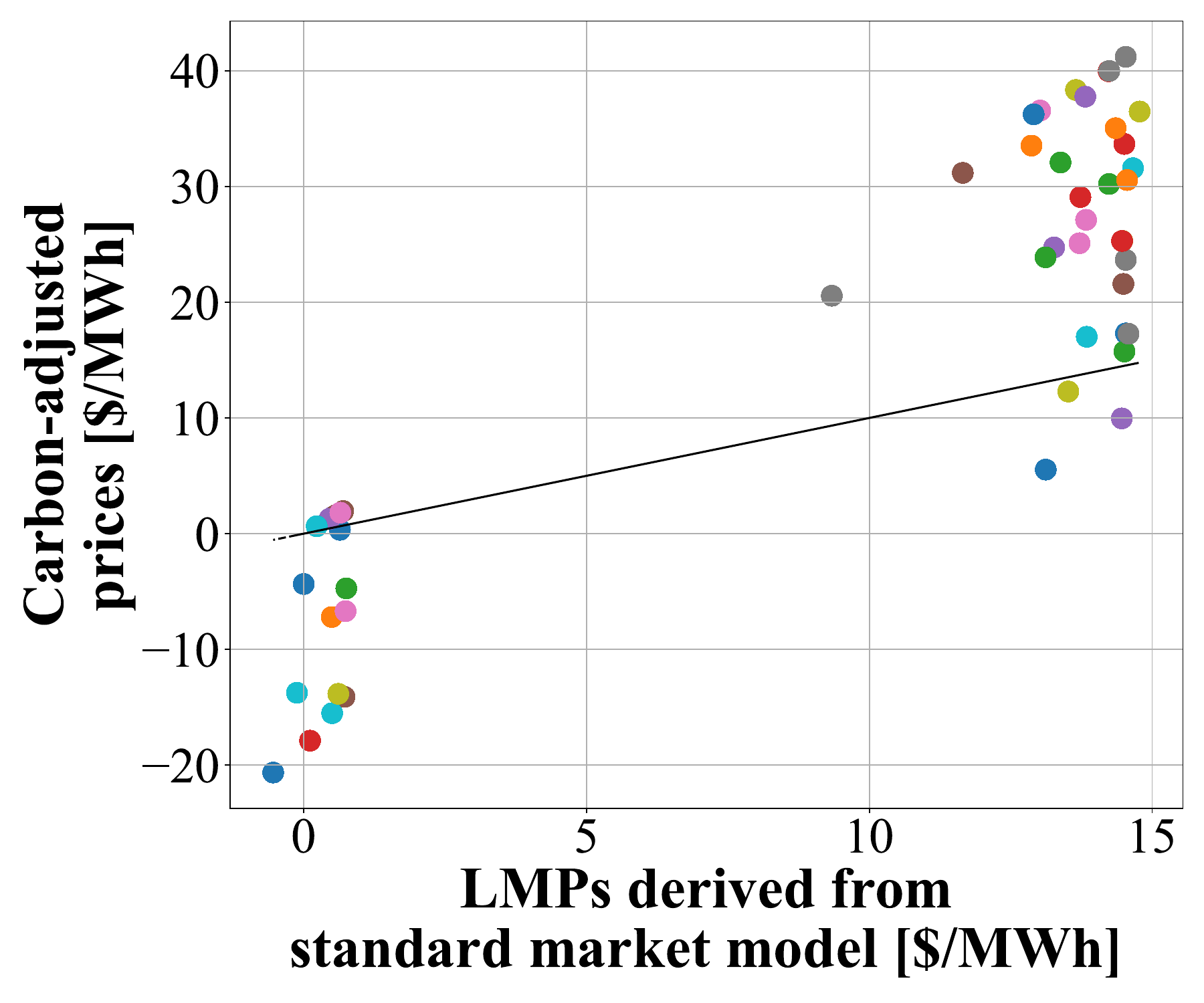}
        \caption{Standard v.s. carbon-adjusted prices.}
        \label{fig:demandcap_p}
    \end{minipage}
    \hfill
    \begin{minipage}{0.23\textwidth}
        \centering
        \includegraphics[width=\textwidth]{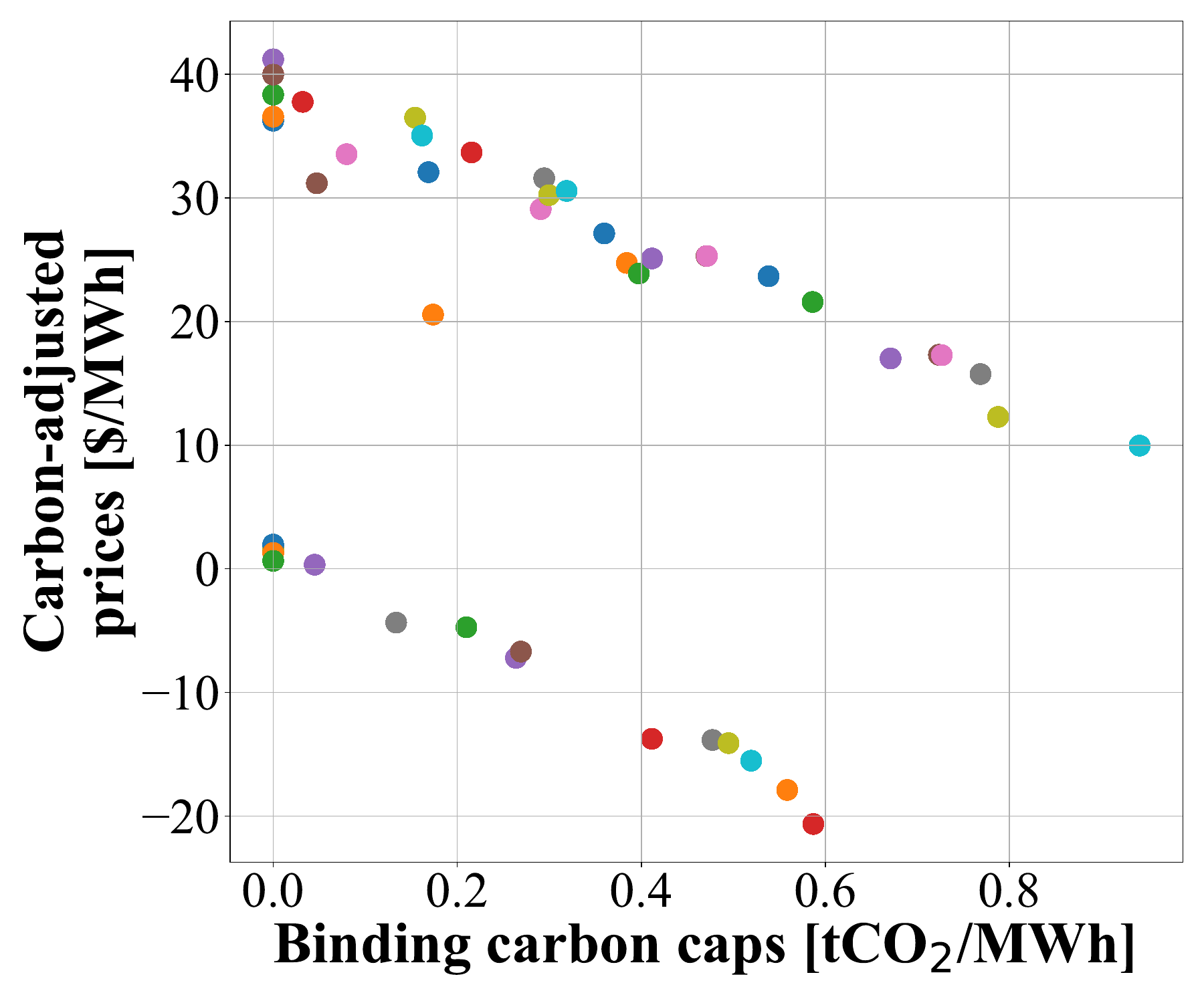}
        \caption{Binding carbon caps-prices.}
        \label{fig:demandcap_cap}
    \end{minipage}
\end{figure}

\subsubsection{Carbon-Adjusted Prices in Congested RTS-GMLC System}
We theoretically prove that the carbon adjustments exhibit distinct monotonic patterns: $\lambda_{G,g}$ for generators is decreasing in their carbon intensity, whereas $\lambda_{D,d}$ for consumers decreases as their carbon caps tighten. Despite these differing adjustments, both sides transact at carbon-adjusted prices: generators receive $\lambda_{P,i:g\in\mathcal{G}_i}+\lambda_{G,g}$, while consumers pay $\lambda_{P,i:d\in\mathcal{D}_i}-\lambda_{D,d}$. These prices are also affected by network congestion, as reflected in variations in $\lambda_{P}$. We next analyze how carbon caps impact these carbon-adjusted prices in the RTS-GMLC system \cite{barrows2019ieee} considering transmission congestion. Since the behavior of generators parallels that analyzed in the carbon cost model (Section VI.B \cite{jiang2026consumer}): within the same congested region, where $\lambda_{P}$ is roughly the same, lower-emission generators obtain higher carbon-adjusted prices, but across different congested regions, the relative ordering of carbon-adjusted prices is ambiguous; we focus our analysis here exclusively on the consumer side.

The RTS-GMLC system has 73 buses, 120 branches, 158 generators, and 51 loads. 
We assign emission factors for each generator based on their assigned fuel type and data from the US Department of Energy \cite{emissiondata}. Specifically, we assign $e_G=\{0.6042, 0.7434, 0.9606\}$ for natural gas, oil, and coal generators, respectively, and assume that solar, wind and hydro have $e_G=0$.
The generation costs lie in the range of $[0,74.64]$\$/MWh, where the renewable generators have a cost of 0\$/MWh. 
We draw consumer utility values $u_D$ from a uniform distribution in the range of $[20,80]$~\$/MWh. We further set $P_{D,d}^{\min}=0.8\times P_d$ and $P_{D,d}^{\max}=1.2\times P_d$, where $P_d$ is the baseline system load value, and we model congestion by incorporating transmission line limits to the RTS-GMLC system. We randomly assign consumer carbon caps $\overline{Q}_D$ in $[0,1]$tCO$_2$/MWh.

Fig. \ref{fig:demandcap_p} illustrates the consumer carbon-adjusted prices against the LMPs from the standard market clearing. Here, the x-axis and y-axis represent the LMP and its corresponding carbon-adjusted price, respectively. Markers above (or below) the equal black line represent loads facing higher (or lower) prices post-adjustment. The resulting carbon-adjusted prices are visibly clustered into a low-cost group and a high-cost group, each exhibiting a distinct deviation from the standard LMPs. Consumers at low-price nodes in the standard market face lower carbon-adjusted prices, which will lead to higher electricity consumption. Interestingly, these consumers are mostly concentrated in Region 3, which is the most low-carbon among the three regions, featuring abundant wind and solar generators. In contrast, consumers at higher-priced nodes face even higher prices after the carbon adjustment. This is because our carbon cap model promotes increased renewable generation, which will aggravate any pre-existing congestion caused by renewable dispatch in the standard scenario.  

Fig. \ref{fig:demandcap_cap} depicts the relationship between the binding carbon caps and the resulting carbon-adjusted prices. For clarity, we select all consumers subject to binding carbon caps and arrange them in ascending order of their cap values. In Fig. \ref{fig:demandcap_cap}, the x-axis shows ascending binding carbon cap values, and the y-axis represents carbon-adjusted prices. Fig. \ref{fig:demandcap_cap} reveals that within each cluster, consumers subject to stricter (lower) binding carbon caps generally face higher carbon-adjusted prices. Remarkably, 10 consumers, representing 26.15\% of the total load (2587.2 out of 9893.2 MWh), are actually paid to consume electricity (i.e., their carbon-adjusted prices are negative), receiving a total of \$34,560.82. Meanwhile, the highest amount that could potentially be paid by generators (carbon-adjusted prices are negative) is only \$27,328.34. This result highlights an important implication: to ensure that strict individual carbon caps are not violated, highly constrained consumers may need to bear extra costs, which in effect subsidizes other consumers with larger caps. For example, consumers with lower carbon caps in high-carbon Regions 1 and 2 may effectively compensate those with higher carbon caps in the low-carbon Region 3 to increase their demand, thereby incentivizing additional renewable generation. This can be interpreted as an implicit bonus for carbon-agnostic consumers submitting higher carbon caps.

\subsection{Comparison between Carbon Caps and Carbon Costs}
\label{sec52}
In this section, we compare the impacts of carbon caps and carbon costs \cite{jiang2026consumer} on market-clearing results using the same RTS‑GMLC system introduced above. We design the following simulation setup:

\textit{(1)} We first choose a set of carbon costs $c_D$ from a uniform distribution in the range of $[10, 60]$\$/tCO$_2$ with step size 0.1 and solve the carbon cost model in \cite{jiang2026consumer}. 

\textit{(2)} We calculate the average carbon emissions per consumer as $\overline{Q}_{D,d} = E_{D,d}/P_{D,d}$\footnote{In our numerical setting, $P_{D,d}^{\min}>0$ for $\forall d \in \mathcal{D}$, therefore, $P_{D,d}>0$.}, where $E_{D,d}$ and $P_{D,d}$ are obtained from the solution in step \textit{(1)}.

\textit{(3)} We then set the carbon cap $\overline{Q}_{D,d}$ for each consumer equal to values calculated from step \textit{(2)} and solve the carbon cap model (\ref{eq1coo}).

Under this setting, we deliberately calibrate the carbon cap model so that each consumer's cap equals their average emission intensity under the carbon cost model.  
We repeat steps \emph{(1)}–\emph{(3)} 600 times and the results are analyzed below.

\subsubsection{System-level Results}
\label{section521}
\begin{figure}[!t]
    \centering
    \includegraphics[width=\linewidth]{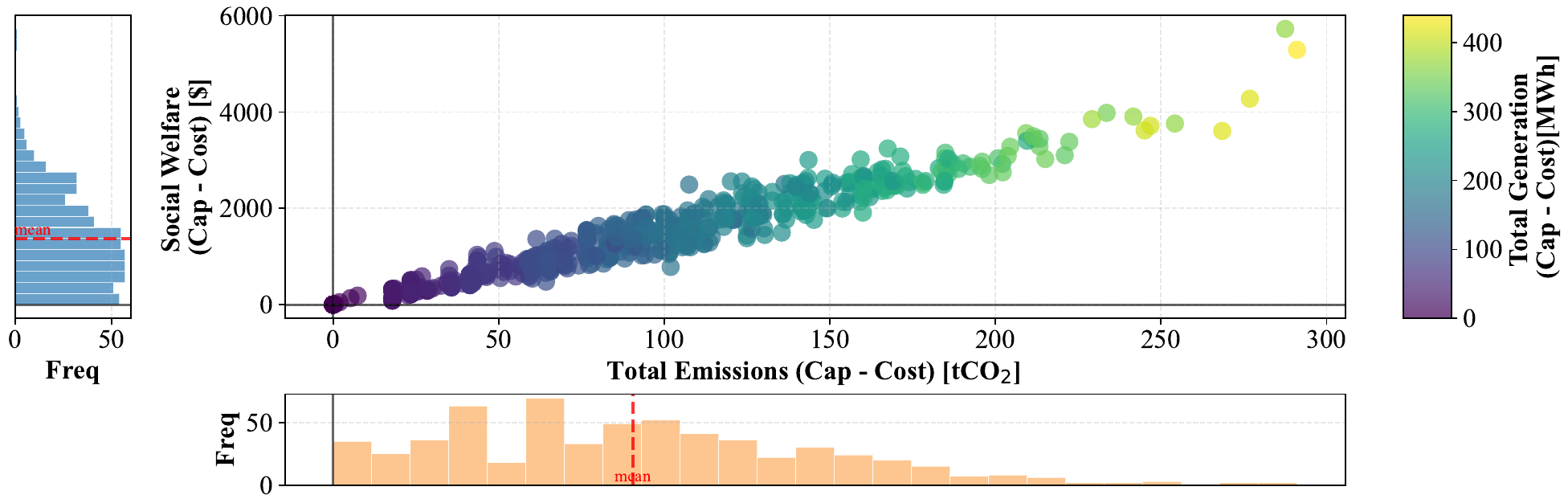}
    \caption{Differences of system-level results, i.e., social welfare, total emissions, and total generation, between the carbon cap model and the carbon cost model.}
    \label{fig:two_diff}
\end{figure}

We first focus on system-level results, i.e., differences of social welfare $u_D^\intercal P_D-c_G^\intercal P_G$, total emissions $\mathbf{1}^\intercal E_D$ and total generation $\mathbf{1}^\intercal P_G$
between the carbon cap model and the carbon cost model. The results are presented in Fig. \ref{fig:two_diff}, where the x-axis and y-axis represent the total emission difference and the social welfare difference between the carbon cap model and the carbon cost model, respectively, while the color of each marker indicates the total generation difference between the two models. In addition, two marginal histograms are provided alongside the main figure: one on the left shows the distribution of social welfare differences, and one at the bottom shows the distribution of total emission differences. In both histograms, the red dashed lines indicate the mean values of the respective distributions. Note that under our simulation setup, the optimal dispatch of the carbon cost model is a feasible solution for the carbon cap model, with all carbon cap constraints ~\eqref{eq1cho} binding. Consequently, the social welfare under the carbon cap model is inherently greater than or equal to that under the carbon cost model. This is validated in Fig. \ref{fig:two_diff}, i.e., all social welfare difference values (y-axis) under the carbon cap model consistently exceed those under the carbon cost model, ranging from \$0 to \$5726.7 with a mean of \$1363.3. 
Regarding total emission differences (x-axis), all values remain non-negative, ranging from $0\text{ tCO}_2$ to $291.1\text{ tCO}_2$ with a mean of $90.56\text{ tCO}_2$.
As illustrated in the figure, this emission increase under the carbon cap model is primarily driven by the total generation increase, indicating that the carbon cap model dispatches more load compared to its carbon cost counterpart. A deeper inspection reveals that all consumers' carbon cap constraints are binding (i.e., operating exactly at their specified carbon caps) under the carbon cap model. In summary, \emph{although the carbon cap model achieves the same per-unit carbon intensity for each consumer as the carbon cost model, it achieves higher social welfare and total generation, albeit at the expense of higher total emissions.} This stems from the structural difference between hard carbon cap bounds and objective penalties: the carbon cap model unlocks electricity consumption whose marginal social benefit consistently exceeds the marginal generation cost as long as the carbon cap constraint is satisfied. Finally, welfare differences are positively and nearly linearly correlated with emission differences, which implies a nearly constant marginal welfare return per unit of additional emissions ($\Delta \text{social welfare} / \Delta \text{ carbon emission}$).
\setlength{\abovedisplayskip}{6pt}
\setlength{\belowdisplayskip}{6pt}
\begin{figure}[!t]
    \centering
    \begin{subfigure}{0.23\textwidth}
        \centering
        \includegraphics[width=\linewidth]{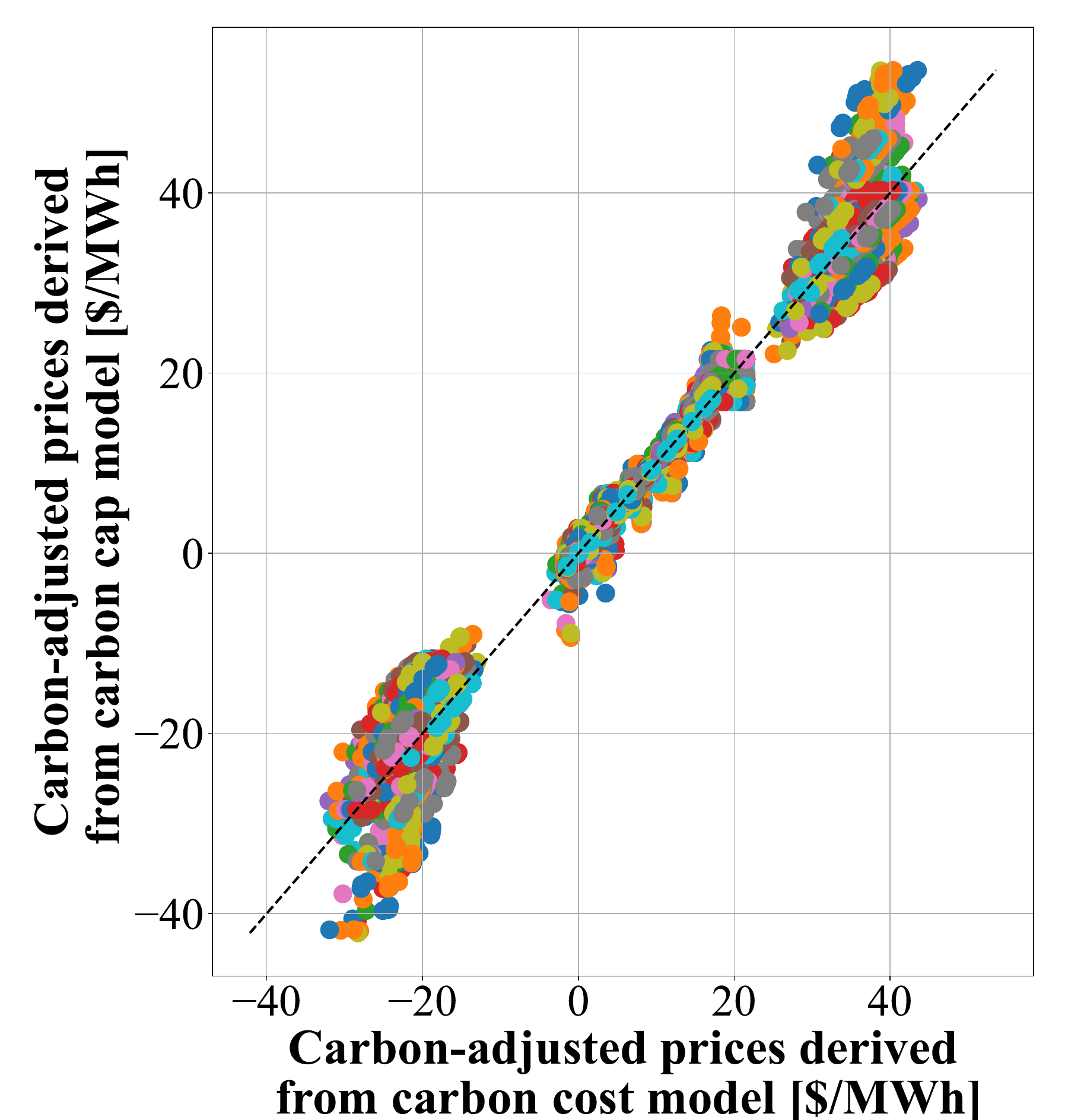}
        \caption{Generators.}
        \label{fig:twp_genp}
    \end{subfigure}
    \hfill
    \begin{subfigure}{0.23\textwidth}
        \centering
        \includegraphics[width=\linewidth]{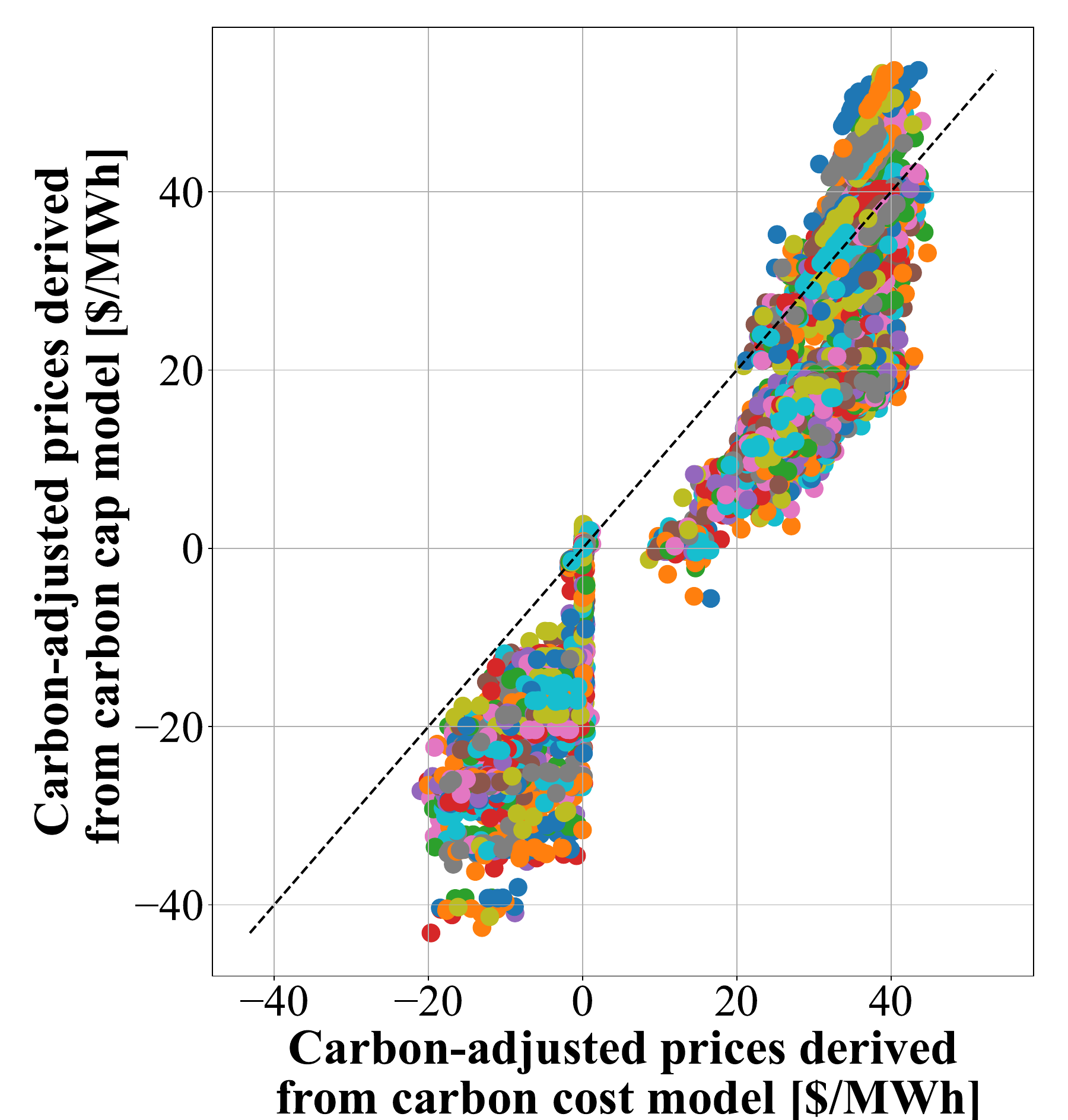}
        \caption{Consumers.}
        \label{fig:two_loadp}
    \end{subfigure}
    \caption{\small Comparison of carbon-adjusted prices derived from the carbon cap model versus the carbon cost model for generators (left) and consumers (right).}
    \label{fig:twomodels-adjustments}
\end{figure}

\begin{figure*}[!t]
    \centering
    \begin{subfigure}{0.33\textwidth}
        \centering
        \includegraphics[width=\linewidth]{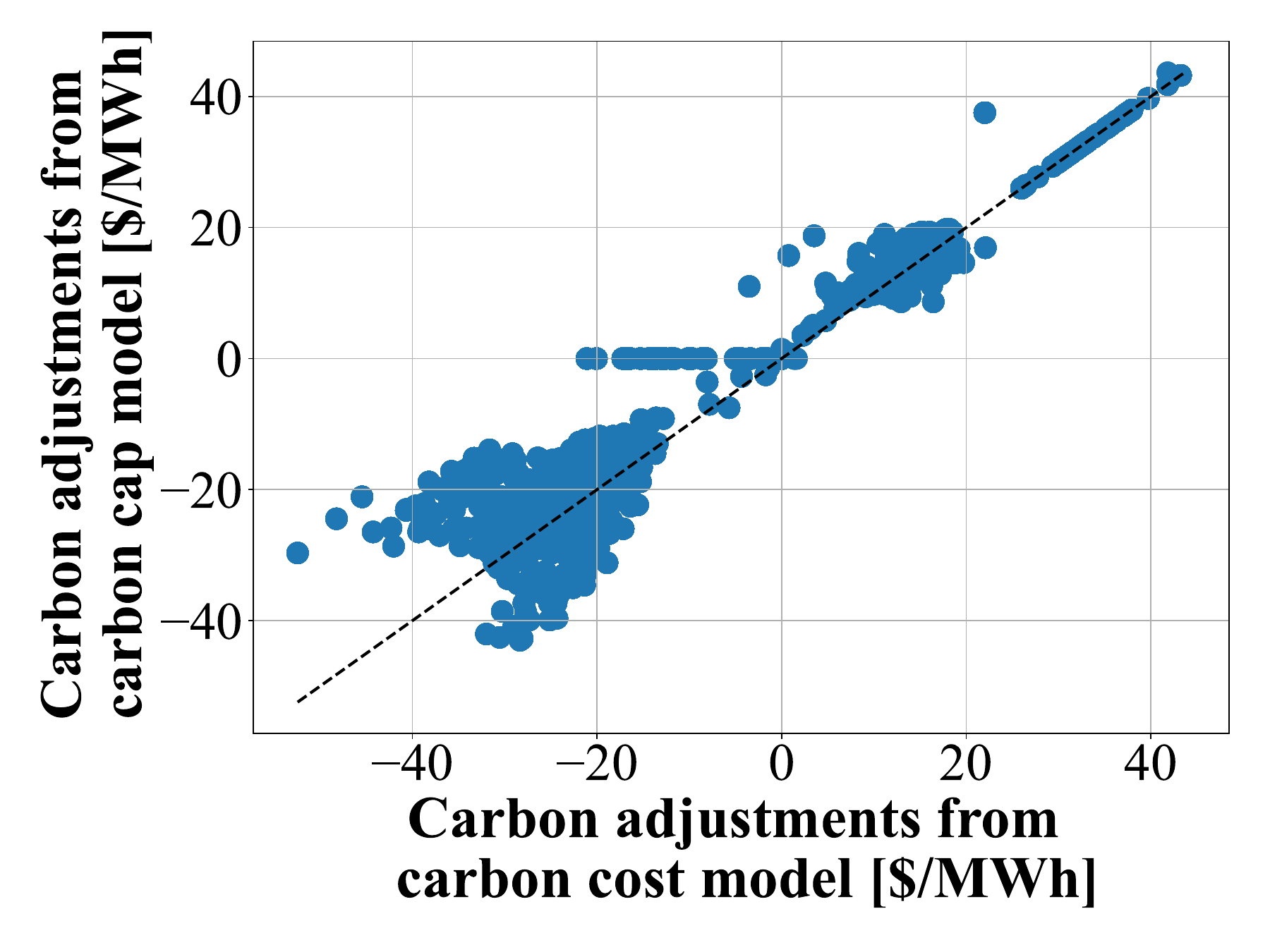}
        \caption{Generators $\lambda_{G}$.}
        \label{fig:twp_genp2}
    \end{subfigure}
    \hfill
    \begin{subfigure}{0.33\textwidth}
        \centering
        \includegraphics[width=\linewidth]{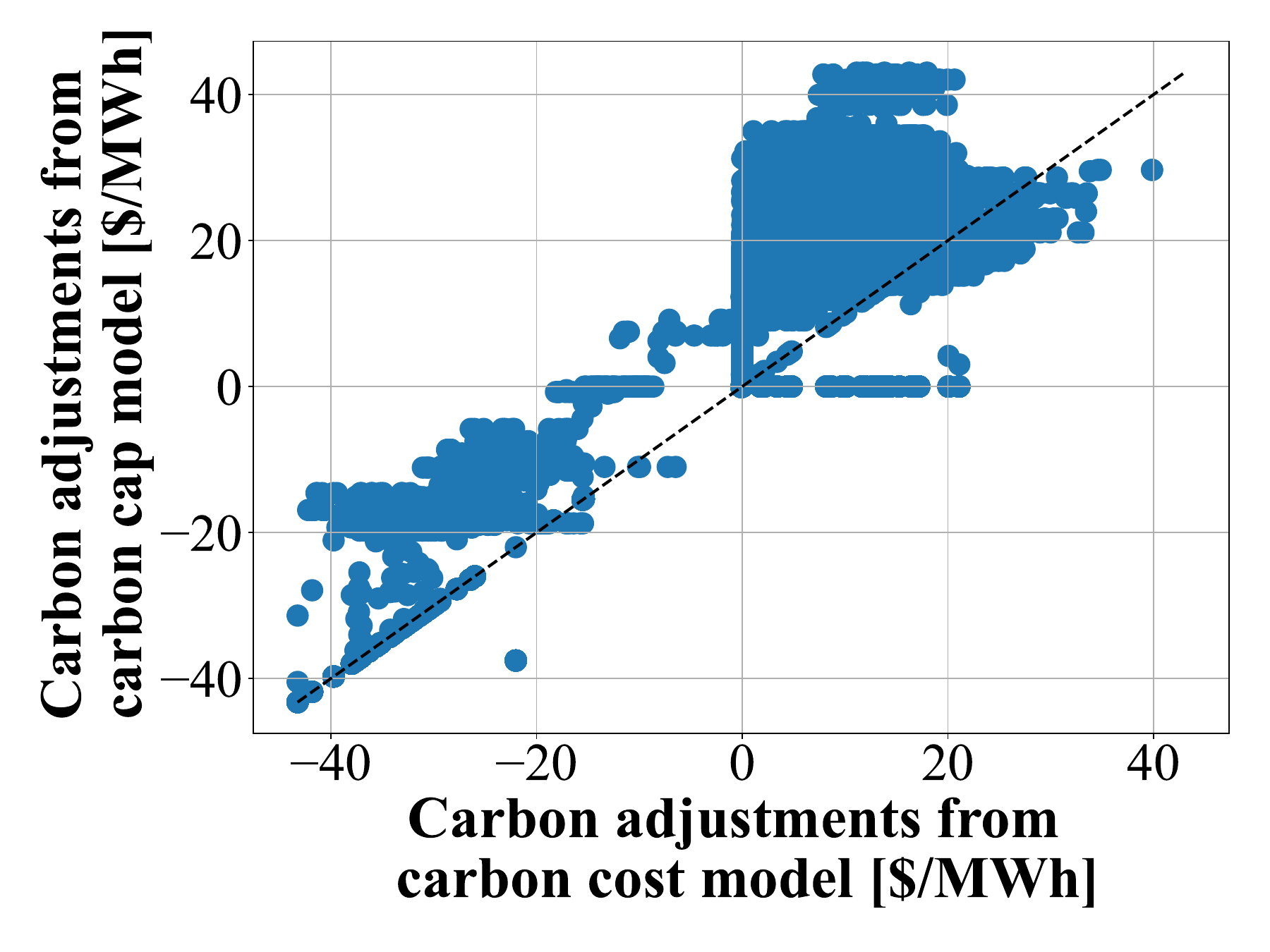}
        \caption{Consumers $\lambda_D$.}
        \label{fig:two_loadp2}
    \end{subfigure}
    \hfill
    \begin{subfigure}{0.33\textwidth}
        \centering
        \includegraphics[width=\linewidth]{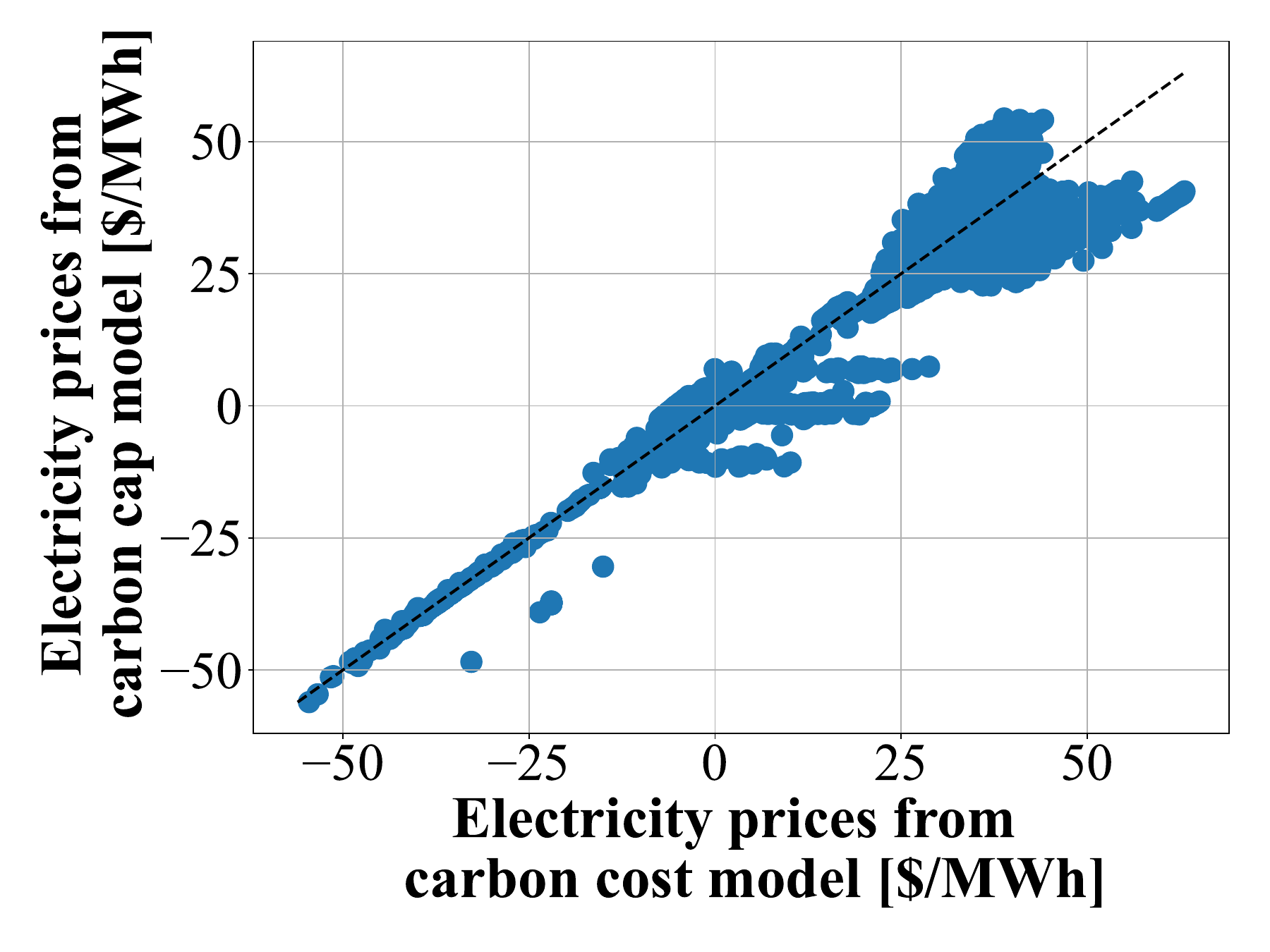}
        \caption{Nodal Prices $\lambda_P$.}
        \label{fig:two_electricityp}
    \end{subfigure}
    \caption{\small Comparison of carbon adjustments for generators (left) and consumers (middle) and nodal prices (right) derived from the carbon cap model versus the carbon cost model.}
    \label{fig:twomodels-adjustments2}
\end{figure*}

\subsubsection{Carbon-Adjusted Prices} To further clarify why total generation increases under the carbon cap model, we next examine the carbon-adjusted prices produced by the two models. 
The outcomes are presented in Fig. \ref{fig:twomodels-adjustments}. Here, the x-axis and y-axis denote the carbon-adjusted prices from the carbon cost model and the carbon cap model, respectively. Markers above (or below) the black line indicate generators or loads that experience higher (or lower) prices in the carbon cap model.

For generators (Fig. \ref{fig:twomodels-adjustments}a), the carbon-adjusted prices align closely with the equal reference line. While the low- and high-price groups exhibit greater deviations, the middle range shows tighter clustering. 
For consumers (Fig. \ref{fig:twomodels-adjustments}b), most markers fall below the equal reference line, which means most consumers get lower carbon-adjusted prices under the carbon cap model compared to the carbon cost model. These price reductions lead to higher loads, which is consistent with the increase in total consumption (generation) observed in Fig. \ref{fig:two_diff}. 

Although Fig. \ref{fig:twomodels-adjustments}a suggests that applying carbon caps yields a similar impact on generator carbon-adjusted prices as enforcing carbon costs, total generation increases under the carbon cap model (as shown in Fig. \ref{fig:two_diff}). We next investigate how dispatched generation changes across the two models. The generation differentials are reported in Appendix \ref{appendixF}. Fig. \ref{fig:twomodels-gen} shows that renewable, oil, and coal generators maintain broadly comparable generation levels under the two models, whereas several natural gas generators are dispatched more under the carbon cap model. This suggests that the higher demand served under the carbon cap model is accommodated primarily by natural gas units. We further examine the corresponding changes in generator profits. As shown in Fig. \ref{fig:twomodels-genprofit}, most renewable generators experience a slight profit decrease under the carbon cap model, while only two coal generators obtain marginal profit increases. In contrast, most natural gas generators earn higher profits. Notably, these profit gains extend to more natural gas units whose dispatched generation does not increase (in Fig. \ref{fig:twomodels-gen}), indicating that their higher profitability is mainly driven by higher carbon-adjusted prices. Taken together, these results suggest that the carbon cap model creates stronger economic incentives for natural gas generators. In contrast, the carbon cost model tends to yield higher profits for renewable generators, which may provide relatively stronger long-term investment incentives for low-carbon generation.


\subsubsection{Carbon Adjustments and Electricity Prices} We next investigate how carbon caps and carbon costs separately affect carbon adjustments ($\lambda_G$ and $\lambda_{D}$) and nodal prices ($\lambda_P$). As noted in Section \ref{sec23}, when carbon adjustments and nodal prices are considered separately, $\lambda_G$, $\lambda_D$ and $\lambda_P$ are not uniquely determined. To avoid the impacts of non-uniqueness, for each scenario, we correct $\lambda_G$, $\lambda_D$ and $\lambda_P$ in the carbon cost model by $\Delta\lambda$, which is defined as follows:
\begin{equation}
\Delta\lambda   = \lambda_{D,d^\star}^{\mathrm{cost}}
- \lambda_{D,d^\star}^{\mathrm{cap}},
\qquad
where \quad d^\star = \operatorname*{arg\,min}_{d\in\mathcal D}\lambda_{D,d}^{\mathrm{cost}}. 
\end{equation}
The corrected carbon adjustments and nodal prices from the carbon cost model are obtained by
\begin{subequations}
\label{eqms2}
    \begin{align}&\tilde{\lambda}^{cost}_{P,i}=\lambda^{cost}_{P,i}-\Delta\lambda,\label{eq9a2}\\
    &\tilde{\lambda}^{cost}_{G,g} = \lambda^{cost}_{G,g} + \Delta\lambda,\\
    &\tilde{\lambda}^{cost}_{D,d} = \lambda^{cost}_{D,d} - \Delta\lambda.
    \end{align}
\end{subequations}
With this correction, the carbon adjustments for most carbon-sensitive consumers are made identical across the two models for each scenario. The comparison results are presented in Fig. \ref{fig:twomodels-adjustments2}, where, in each subfigure, the x-axis and y-axis denote the variables from the carbon cost model and the carbon cap model, respectively.

As shown in Fig. \ref{fig:twomodels-adjustments2}a, almost all points fall in the first and third quadrants, indicating that carbon costs and carbon caps yield carbon adjustments in the same direction for generators. The points in the third quadrant are more dispersed around the equal line than those in the first quadrant. As established in Theorem \ref{theoremodv}, lower-emitting generators receive higher carbon adjustments, and vice versa. Consequently, carbon caps and carbon costs yield very similar (or even identical) carbon adjustments for renewable generators (see the region where both adjustments exceed 30\$/MWh), whereas they yield different carbon adjustments for carbon-intensive generators (see the region where both adjustments are below -15 \$/MWh).

In Fig. \ref{fig:twomodels-adjustments2}b, unlike Fig. \ref{fig:twomodels-adjustments2}a, the carbon adjustments for consumers show a clear upward deviation from the equal line. This indicates that, for most consumers, carbon caps lead to higher carbon adjustments than carbon costs, which is consistent with the lower carbon-adjusted prices in Fig. \ref{fig:twomodels-adjustments}. In Fig. \ref{fig:twomodels-adjustments2}c, in the lower nodal price region, where both prices are below -25\$/MWh, all data points lie close to the equal line. This indicates that carbon caps and costs yield similar congestion results in the lower nodal price region.

\subsection{{\blue Sensitivity Analysis for Different Proportions of Carbon-Sensitive Loads}}
\begin{table}[b]\footnotesize
\renewcommand{\arraystretch}{1.1}
\setlength{\tabcolsep}{3.2pt}
\centering
\caption{{\blue Market-clearing results for different proportions of carbon-sensitive loads.}}
\label{tabIncrcarbon}
\begin{tabular}{c|c|c|c|c}
\hline
Proportions 
& Models
& \begin{tabular}[c]{@{}c@{}}Total Carbon\\~[tCO$_2$]\end{tabular}
& \begin{tabular}[c]{@{}c@{}}Total Generation\\~[MWh]\end{tabular}
& \begin{tabular}[c]{@{}c@{}}Total Generation\\Cost [\$]\end{tabular}\\
\hline
\hline
Standard
& -- &3699.25  & 10260 & 74170.31 \\
\hline

\multirow{2}{*}{50\%}
& Costs & 3691.05 $\pm$ 18.64 & 10248.55 $\pm$ 29.11& 74012.21 $\pm$ 399.66 \\
& Caps  & 3691.44 $\pm$ 18.13              & 10249.20 $\pm$ 28.29              & 74021.59 $\pm$ 388.06                \\
\hline

\multirow{2}{*}{60\%}
& Costs & 3662.17 $\pm$ 46.81 & 10204.67 $\pm$ 69.99 & 73412.16 $\pm$ 945.32 \\
& Caps  & 3664.98 $\pm$ 43.97  & 10209.36 $\pm$ 65.26               & 73478.03 $\pm$ 880.44               \\
\hline

\multirow{2}{*}{70\%}
& Costs & 3604.52 $\pm$ 87.26 & 10131.99 $\pm$ 101.54 & 72485.30 $\pm$ 1301.82 \\
& Caps  & 3613.21 $\pm$ 80.54                & 10147.05 $\pm$ 91.09                & 72695.68 $\pm$ 1168.54                \\
\hline

\multirow{2}{*}{80\%}
& Costs & 3468.39 $\pm$ 150.55 & 10035.98 $\pm$ 118.98 & 71611.90 $\pm$ 1332.28 \\
& Caps  &  3493.24 $\pm$ 136.08              & 10077.80 $\pm$ 102.97               & 72245.22 $\pm$ 1266.62                \\
\hline

\multirow{2}{*}{90\%}
& Costs & 3255.49 $\pm$ 120.08 & 9912.94 $\pm$ 107.03 & 70873.90 $\pm$ 1154.28 \\
& Caps  & 3309.52 $\pm$ 105.03               & 10001.90 $\pm$ 97.66               & 72349.59 $\pm$ 1366.18                \\
\hline

\multirow{2}{*}{100\%}
& Costs & 3124.04 $\pm$ 89.70 & 9818.28 $\pm$ 87.46 & 70390.73 $\pm$ 1040.61 \\
& Caps  & 3214.60 $\pm$ 82.70               & 9962.79 $\pm$ 96.90               & 72870.59 $\pm$ 1649.31                \\
\hline

\end{tabular}
\end{table}

{\blue We next explore how the results change as the fraction of carbon-sensitive loads, i.e., the fraction of loads that submit non-zero carbon costs or lower enough carbon caps, changes. To investigate this, based on the same setup in Section \ref{sec52}, we consider 6 different cases, where the fraction of carbon-sensitive consumers varies from 50\% to 100\% in increments of 10\%. 
For each participation level, we randomly select the corresponding fraction of consumers to be carbon-sensitive, while all remaining consumers are assumed to submit zero carbon costs. Each selected carbon-sensitive consumer is then assigned a nonzero carbon cost randomly drawn from the range $[10,60]$\$/tCO$_2$. Based on the assigned parameters, for each participation level, we first solve the carbon cost model. We then calibrate the carbon caps using the resulting carbon allocations: for each consumer submitting a nonzero carbon cost, we set its carbon cap equal to its average carbon emission intensity under the carbon cost model, while carbon-agnostic consumers submitting zero carbon costs are assigned a cap of $1$ tCO$_2$/MWh. Finally, we solve the carbon cap model using these calibrated caps. We run our experiment 600 times, each time with a different set of randomly selected carbon-sensitive loads and carbon costs. Table \ref{tabIncrcarbon} shows the average and standard deviation metrics for two models, with the first row showing the results for standard (carbon-agnostic) model.

Table \ref{tabIncrcarbon} shows a clear trend: increasing consumer carbon-aware participation leads to lower total generation and lower total carbon emissions. The generation-reduction and emission-reduction effect become particularly pronounced at high participation levels. When all loads are carbon-sensitive, total emissions decrease from 3699.25~tCO$_2$ in the standard market to 3124.04~tCO$_2$ under the carbon cost model and 3214.60~tCO$_2$ under the carbon cap model, corresponding to reductions of 15.55\% and 13.10\%, respectively, and total generations decrease from 102,60~MWh to 9818.28~MWh under the carbon cost model and 9962.79~MWh under the carbon cap model, corresponding to reductions of 4.31\% and 2.90\%, respectively. The two mechanisms produce nearly identical outcomes when the share of carbon-sensitive loads is relatively small (e.g. at 50\% or 60\%), but their differences become increasingly pronounced as consumer participation grows. At 50\% participation, the differences between the carbon cost and carbon cap models are negligible across all three system-level metrics. In contrast, at 100\% participation, the carbon cap model results in 2.90\% higher total emissions, 1.47\% higher total generation, and 3.52\% higher generation costs than the carbon cost model. This means that as the level of carbon-aware participation increases, different ways of expressing carbon preferences in the electricity market lead to increasingly pronounced differences in market-clearing outcomes. One notable observation is that the variation in outcomes becomes much larger when the proportion of carbon-sensitive loads reaches 80\%–90\%. This suggests that, in the RTS-GMLC system, the locations of carbon-sensitive loads become increasingly important at 80\%–90\% participation levels, exerting a stronger influence on both carbon-reduction performance and market-clearing outcomes than in cases with other participation levels.}

\vspace{-5pt}

\section{Conclusions}
\label{sec6}
In this paper, we propose a new perspective for consumers to express their carbon preferences as carbon caps in the electricity market. We reformulate our centralized carbon cap model into an equivalent equilibrium model, which gives rise to additional carbon-adjusted prices in both generators' and consumers' decision-making. We prove that lower-emitting generators and carbon-sensitive consumers with higher carbon caps will face higher carbon adjustments. We further compare how submitting carbon caps versus carbon costs shapes market-clearing results in different ways. Our results reveal that consumers' carbon payments are allocated differently under the two models: in the carbon cap model, all carbon payments go to generators, whereas a portion of these payments, characterized by $\sum_{d\in \mathcal{D}}c_{D,d}E_{D,d}$, is centrally collected in the carbon cost model. In addition, we identify a carbon congestion fee in the carbon cap model, analogous to the transmission congestion fee, that arises from carbon adjustments, and compare it with a corresponding counterpart in the carbon cost model. 

This paper opens up several avenues for future work. First, as discussed in Section \ref{sec3}, we establish a qualitative correspondence between submitting carbon caps and carbon costs. As a natural extension, we plan to examine how consumers should choose their carbon costs and carbon caps so that the two represent equivalent carbon preferences. We are also interested in how submitting carbon preferences from the consumption side differs from the special versions introduced in Section \ref{sec4}, which account for carbon emissions on the generation side. In particular, we plan to further analyze how costs and profits are distributed differently among participants between the carbon cap/cost model and their special versions. {\blue Another promising direction is to extend the current single-period framework to a multi-period setting. In the present model, emission reductions are achieved primarily through generation redispatch and load reduction within a single time period. This formulation, however, cannot capture demand-side temporal load flexibility and generation-side time-varying renewable generation availability. A multi-period extension would explicitly model such intertemporal dynamics and enable us to investigate when and how carbon-sensitive consumers with different carbon preferences shift their electricity consumption toward periods with greater availability of low-carbon generation.} Finally, we plan to extend our analysis by investigating how short-term carbon-aware market-clearing models influence long-term capacity planning.

\begin{acks}
This work was supported by the National Science Foundation under Grant Nos. 2328160 and 2325956.
\end{acks}



\bibliographystyle{ACM-Reference-Format}
\bibliography{ref}

@String{Computing = "Computing" }

@String{Springer = "Springer-Verlag" }

@ArtifactSoftware{R,
    title = {R: A Language and Environment for Statistical Computing},
    author = {{R Core Team}},
    organization = {R Foundation for Statistical Computing},
    address = {Vienna, Austria},
    year = {2019},
    url = {https://www.R-project.org/},
}

@misc{irs2025cleanhydrogen,
  title        = {Credit for Production of Clean Hydrogen and Energy Credit},
  author       = {{Internal Revenue Service, Department of the Treasury}},
  year         = {2025},
  month        = {Jan 10},
  howpublished = {\url{https://www.federalregister.gov/documents/2025/01/10/2024-31513/credit-for-production-of-clean-hydrogen-and-energy-credit}},
  note         = {Federal Register, Vol.\ 90, No.\ 6, pp.\ 2224--2329, FR Doc.\ 2024-31513},
}

@article{JIANG2025101870,
title = {Greening the grid: Electricity market clearing with consumer-based carbon cost},
journal = {Sustainable Energy, Grids and Networks},
volume = {43},
pages = {101870},
year = {2025},
author = {Wenqian Jiang and Line Roald}
}

@book{gabriel2012complementarity,
  title="{Complementarity modeling in energy markets}",
  author={Gabriel, Steven A and Conejo, Antonio J and Fuller, J David and Hobbs, Benjamin F and Ruiz, Carlos},
  volume={180},
  year={2012},
  publisher={Springer Science \& Business Media}
}

@article{bezanson2017julia,
  title={Julia: A fresh approach to numerical computing},
  author={Bezanson, Jeff and Edelman, Alan and Karpinski, Stefan and Shah, Viral B},
  journal={SIAM Rev.},
  volume={59},
  number={1},
  pages={65--98},
  year={2017},
  publisher={SIAM}
}

@misc{CarbonPrice1,
  title = "{Setting an internal price on carbon}",
  url = {https://www.goldstandard.org/news/setting-an-internal-price-on-carbon},
  year = 2024,
author = "{Gold Standard}"
}

@misc{CarbonPrice2,
  title = "{The tech giants’ climate commitments}",
  url = {https://emilien-hoet.medium.com/the-tech-giants-climate-commitments-ranked-1e1163725ec5},
  year = 2021,
author = "{Emilien Hoet}"
}

@misc{CarbonPrice3,
  title = "{C-suite guide to internal carbon pricing}",
  url = {https://guidehouse.com/-/media/www/site/downloads/energy/2018/cpu2017csuiteguidefinal.pdf?la=en},
  year = 2017,
author = "{Ecofys, Carbon Disclosure Project, and The Generation Foundation}"
}

@article{jiang2026consumer,
  title={Consumer-Based Carbon Costs: Integrating Consumer Carbon Preferences in Electricity Markets},
  author={Jiang, Wenqian and Rangarajan, Aditya and Roald, Line},
  journal={IEEE Trans. Energy Mark. Policy Regul.},
  year={2026},
  publisher={IEEE}
}

@misc{emissiondata,
  title = {U.S. Department of Energy. 2016.
Environment Baseline, Volume 1: Greenhouse Gas Emissions from the U.S. Power
Sector},
  year = 2016,
author = "{Office of Energy Policy and Systems Analysis}"
}

@inproceedings{jiang2026can,
  title={Can carbon-aware electric load shifting reduce emissions? An equilibrium-based analysis},
  author={Jiang, Wenqian and Huber, Olivier and Ferris, Michael C and Roald, Line},
  booktitle={Proceedings of the 17th ACM International Conference on Future and Sustainable Energy Systems},
  pages={454--468},
  year={2026}
}

@inproceedings{lindberg2021guide,
  title={A guide to reducing carbon emissions through data center geographical load shifting},
  author={Lindberg, Julia and Abdennadher, Yasmine and Chen, Jiaqi and Lesieutre, Bernard C and Roald, Line},
  booktitle={Proceedings of the Twelfth ACM International Conference on Future Energy Systems},
  pages={430--436},
  year={2021}
}

@inproceedings{gorka2025electricityemissions,
  title={Electricityemissions. jl: A framework for the comparison of carbon intensity signals},
  author={Gorka, Joseph and Rhodes, Noah and Roald, Line},
  booktitle={Proceedings of the 16th ACM International Conference on Future and Sustainable Energy Systems},
  pages={19--30},
  year={2025}
}

@article{bialek1996tracing,
  title={Tracing the flow of electricity},
  author={Bialek, Janusz},
  journal={IET Gener. Transm. Distrib.},
  volume={143},
  number={4},
  pages={313--320},
  year={1996},
  publisher={IET}
}

@misc{Googlecommit,
  title = "{Google’s 2026 Environmental Report}",
  url = {https://sustainability.google/google-2026-environmental-report/},
  year = 2026
}

@article{barrows2019ieee,
  title={The {IEEE} reliability test system: A proposed 2019 update},
  author={Barrows, Clayton and Bloom, Aaron and Ehlen, Ali and Ik{\"a}heimo, Jussi and Jorgenson, Jennie and Krishnamurthy, Dheepak and Lau, Jessica and McBennett, Brendan and O’Connell, Matthew and Preston, Eugene and others},
  journal={IEEE Trans. Power Syst.},
  volume={35},
  number={1},
  pages={119--127},
  year={2019},
  publisher={IEEE}
}

@article{kirschen1997contributions,
  title={Contributions of individual generators to loads and flows},
  author={Kirschen, Daniel and Allan, Ron and Strbac, Goran},
  journal={IEEE Trans. Power Syst.},
  volume={12},
  number={1},
  pages={52--60},
  year={1997},
  publisher={IEEE}
}

@article{kang2015carbon,
  title={Carbon emission flow from generation to demand: A network-based model},
  author={Kang, Chongqing and Zhou, Tianrui and Chen, Qixin and Wang, Jianhui and Sun, Yanlong and Xia, Qing and Yan, Huaguang},
  journal={IEEE Trans. Smart Grid},
  volume={6},
  number={5},
  pages={2386--2394},
  year={2015},
  publisher={IEEE}
}

@article{chen2024carbon,
  title={Carbon-aware optimal power flow},
  author={Chen, Xin and Sun, Andy and Shi, Wenbo and Li, Na},
  journal={IEEE Trans. Power Syst.},
  year={2024},
  publisher={IEEE}
}

@techreport{present2024choosing,
  title={Choosing the best carbon factor for the job: Exploring available carbon emissions factors and the impact of factor selection},
  author={Present, Elaina and Gagnon, Pieter and Wilson, Eric JH and Merket, Noel and White, Philip R and Horowitz, Scott},
  year={2024},
  institution={National Renewable Energy Laboratory (NREL), Golden, CO (United States)}
}

@article{radovanovic2022carbon,
  title={Carbon-aware computing for datacenters},
  author={Radovanovi{\'c}, Ana and Koningstein, Ross and Schneider, Ian and Chen, Bokan and Duarte, Alexandre and Roy, Binz and Xiao, Diyue and Haridasan, Maya and Hung, Patrick and Care, Nick and others},
  journal={IEEE Trans. Power Syst.},
  volume={38},
  number={2},
  pages={1270--1280},
  year={2022},
  publisher={IEEE}
}

@misc{Microsoftcommit,
  title = "{Microsoft's 2026 Environmental Sustainability Report}",
  url = {https://www.microsoft.com/en-us/corporate-responsibility/topics/sustainability/report/},
  year = 2026
}

@misc{USEP,
  title = "{Renewable Energy Certificates (RECs)}",
  howpublished = {\url{https://www.epa.gov/green-power-markets/247-hourly-matching-electricity}},
  note = {Online: accessed on September 15, 2026.},
  year = 2026,
author = "{US EPA}"
}

@misc{EECS,
  title = "{European Energy Certificate System}",
  howpublished = {\url{https://www.aib-net.org/eecs}},
  note = {Online: accessed on September 15, 2026.},
  year = 2026,
author = "{Associated of Issuing Bodies}"
}

@inproceedings{cho2026pglib,
  title={PGLib-CO2: A Power Grid Library for Real-Time Computation and Optimization of Carbon Emissions},
  author={Cho, Young-ho and Ko, Min-Seung and Zhu, Hao},
  booktitle={Proceedings of the 17th ACM International Conference on Future and Sustainable Energy Systems},
  pages={545--555},
  year={2026}
}

@inproceedings{acun2023carbon,
  title={Carbon explorer: A holistic framework for designing carbon aware datacenters},
  author={Acun, Bilge and Lee, Benjamin and Kazhamiaka, Fiodar and Maeng, Kiwan and Gupta, Udit and Chakkaravarthy, Manoj and Brooks, David and Wu, Carole-Jean},
  booktitle={Proceedings of the 28th ACM International Conference on Architectural Support for Programming Languages and Operating Systems, Volume 2},
  pages={118--132},
  year={2023}
}

@article{cao2022toward,
  title={Toward a systematic survey for carbon neutral data centers},
  author={Cao, Zhiwei and Zhou, Xin and Hu, Han and Wang, Zhi and Wen, Yonggang},
  journal={IEEE Commun. Surv. \& Tuts.},
  volume={24},
  number={2},
  pages={895--936},
  year={2022},
  publisher={IEEE}
}

@article{goldstein2020carbon,
  title={The carbon footprint of household energy use in the United States},
  author={Goldstein, Benjamin and Gounaridis, Dimitrios and Newell, Joshua P},
  journal={Proceedings of the National Academy of Sciences},
  volume={117},
  number={32},
  pages={19122--19130},
  year={2020},
  publisher={National Academy of Sciences}
}

@article{tabors2021methodology,
  title={Methodology for Calculation of the Marginal Emission Rates from a ComplexCogeneration Facility compared with that of the co-located NY ISO Bus},
  author={Tabors, Richard},
  year={2021}
}

@inproceedings{wiesner2021let,
  title={Let's wait awhile: How temporal workload shifting can reduce carbon emissions in the cloud},
  author={Wiesner, Philipp and Behnke, Ilja and Scheinert, Dominik and Gontarska, Kordian and Thamsen, Lauritz},
  booktitle={Proceedings of the 22nd International Middleware Conference},
  pages={260--272},
  year={2021}
}

@inproceedings{sukprasert2024implications,
  title={On the Implications of Choosing Average versus Marginal Carbon Intensity Signals on Carbon-aware Optimizations},
  author={Sukprasert, Thanathorn and Bashir, Noman and Souza, Abel and Irwin, David and Shenoy, Prashant},
  booktitle={Proceedings of the 15th ACM International Conference on Future and Sustainable Energy Systems},
  pages={422--427},
  year={2024}
}

@inproceedings{vader2022operational,
  title={Operational Carbon Emission Factor Literature Review},
  author={Vader, Nathan},
  booktitle={2022 Building Performance Analysis Conference and SimBuild},
  volume={10},
  pages={298--308},
  year={2022},
  organization={ASHRAE/IBPSA-USA}
}

@misc{GHGp2,
  title = {{GHG} Protocol Scope 2 Guidance},
  url = {https://ghgprotocol.org/scope-2-guidance},
  year = 2026,
}

@article{lindberg2020environmental,
  title={The Environmental Potential of Hyper-Scale Data Centers: Using Locational Marginal {CO$_2$} Emissions to Guide Geographical Load Shifting},
  author={Lindberg, Julia and Lesieutre, Bernard C and Roald, Line},
  journal={arXiv:2010.03379},
  year={2020}
}

@article{zheng2020mitigating,
  title={Mitigating curtailment and carbon emissions through load migration between data centers},
  author={Zheng, Jiajia and Chien, Andrew A and Suh, Sangwon},
  journal={Joule},
  volume={4},
  number={10},
  pages={2208--2222},
  year={2020},
  publisher={Elsevier}
}

@article{ricks2023minimizing,
  title={Minimizing emissions from grid-based hydrogen production in the United States},
  author={Ricks, Wilson and Xu, Qingyu and Jenkins, Jesse D},
  journal={Environ. Res. Lett.},
  volume={18},
  number={1},
  pages={014025},
  year={2023},
  publisher={IOP Publishing}
}

@article{zhang2020flexible,
  title={Flexible grid-based electrolysis hydrogen production for fuel cell vehicles reduces costs and greenhouse gas emissions},
  author={Zhang, Cong and Greenblatt, Jeffery B and Wei, Max and Eichman, Josh and Saxena, Samveg and Muratori, Matteo and Guerra, Omar J},
  journal={Appl. Energy},
  volume={278},
  pages={115651},
  year={2020},
  publisher={Elsevier}
}

@article{knapp2020will,
  title={Will consumers really pay for green electricity? Comparing stated and revealed preferences for residential programs in the United States},
  author={Knapp, Lauren and O'Shaughnessy, Eric and Heeter, Jenny and Mills, Sarah and DeCicco, John M},
  journal={Energy Research \& Social Science},
  volume={65},
  pages={101457},
  year={2020},
  publisher={Elsevier}
}

@article{ruiz_manuel_quantitative_2023,
	title = {Quantitative evaluation of large corporate climate action initiatives shows mixed progress in their first half-decade},
	volume = {14},
	copyright = {2023 The Author(s)},
	issn = {2041-1723},
	url = {https://www.nature.com/articles/s41467-023-38989-2},
	doi = {10.1038/s41467-023-38989-2},
	language = {en},
	number = {1},
	urldate = {2026-09-16},
	journal = {Nature Communications},
	publisher = {Nature Publishing Group},
	author = {Ruiz Manuel, Ivan and Blok, Kornelis},
	month = jun,
	year = {2023},
	pages = {3487},
}

@article{mili_green_2025,
	title = {Green on demand? {Offtaker} preferences for corporate power purchase agreements},
	volume = {196},
	issn = {0301-4215},
	shorttitle = {Green on demand?},
	url = {https://www.sciencedirect.com/science/article/pii/S0301421524004282},
	doi = {10.1016/j.enpol.2024.114408},
	urldate = {2026-09-16},
	journal = {Energy Policy},
	author = {Mili, Sabrina and Côté, Elizabeth},
	month = jan,
	year = {2025},
	pages = {114408},
}

@misc{Sundaramoorthy2024PPA,
  author = {Sundaramoorthy, Senthil and Price, Chris and Wenning, Thomas and Abbas, Ahmad},
  title  = {Power Purchase Agreements: Overview},
  year   = {2024},
  month  = sep,
  doi    = {10.2172/2448179},
  note   = {Oak Ridge National Laboratory Technical Report}
}

@article{xu_system-level_2024,
	title = {System-level impacts of voluntary carbon-free electricity procurement strategies},
	volume = {8},
	issn = {2542-4351},
	url = {https://www.sciencedirect.com/science/article/pii/S2542435123004993},
	doi = {10.1016/j.joule.2023.12.007},
	number = {2},
	urldate = {2026-09-16},
	journal = {Joule},
	author = {Xu, Qingyu and Ricks, Wilson and Manocha, Aneesha and Patankar, Neha and Jenkins, Jesse D.},
	month = feb,
	year = {2024},
	pages = {374--400},
}

@techreport{OShaughnessy2025VoluntaryPower,
  author      = {O'Shaughnessy, Eric and Jena, Sushmita and Salyer, Dani},
  title       = {Status and Trends in the U.S. Voluntary Power Market: 2023 Data},
  institution = {National Renewable Energy Laboratory},
  year        = {2025},
  number      = {NREL/TP-6A20-92289},
  doi         = {10.2172/2584242},
  address     = {Golden, CO},
  type        = {Technical Report}
}

\appendix

\section{Derivation of Equivalent Equilibrium Problem}
\label{appendix1}
To derive the equivalent equilibrium problem for \eqref{eq1coo}, we first obtain the dual feasibility and complementary slackness conditions as follows. 

\underline{Dual feasibility}: The dual feasibility conditions are given by 
\begin{subequations}
\label{carbonbothdualp}
    \begin{align}
    &-c_{G,g}+\lambda_{P,i:g\in\mathcal{G}_i} -\overline{\eta}_{G,g}+\underline{\eta}_{G,g}+\lambda_{G,g}=0,&&\!\!\!\!\!\!\forall g\in \mathcal{G}, ~~:~P_{G,g} \label{carbonbothdualps1}\\
    & u_{D,d}-\lambda_{P,i:d\in\mathcal{D}_i} -\overline{\eta}_{D,d}+\underline{\eta}_{D,d}+\lambda_{D,d}=0,&&\!\!\!\!\!\!\forall d\in \mathcal{D},~~:~P_{D,d}\label{carbonbothdualps2}\\
    &\sum_{j:(i,j)\in \mathcal{L}}\beta_{ij}(\lambda_{P,j}-\lambda_{P,i}-\overline{\eta}_{L,ij}+\underline{\eta}_{L,ij})=0,&& \!\!\!\!\!\forall i\in\mathcal{N}\setminus\rm{ref}, ~ :~\theta_i\label{carbonbothdualps3}\\
    &-\lambda_{G,g}-\lambda_{D ,d}+\lambda_{Q,d}(\overline{Q}_{D,d}-e_{G,g})\le0, &&\!\!\!\!\!\!\forall g\in\mathcal{G}, d\in \mathcal{D}, ~ :\pi_{g,d}\label{carbonbothdualps5} \\
    &\overline{\eta}_{L,ij}\ge 0,
    \quad \underline{\eta}_{L,ij}\ge 0, &&\!\!\!\!\!\!\forall(i,j)\in \mathcal{L},\label{carbonbothdualpd1}\\
    &\overline{\eta}_{G,g}\ge 0,
    \quad \underline{\eta}_{G,g}\ge 0,&& \!\!\!\!\!\!\forall g\in \mathcal{G},\label{carbonbothdualpd2}\\
    &\overline{\eta}_{D,d}\ge 0,
    \quad\underline{\eta}_{D,d}\ge 0,&&\!\!\!\!\!\!\forall d\in \mathcal{D},\label{carbonbothdualpd3}\\
    &\lambda_{Q,d}\ge 0,&& \!\!\!\!\!\!\forall d\in \mathcal{D}, \label{carbonbothdualpd4}
    \end{align}
\end{subequations}
where $\lambda_{P,i:g\in\mathcal{G}_i}$ (or $\lambda_{P,i:d\in\mathcal{D}_i}$) represents the dual variable value of constraint (\ref{eq1coa}) on the bus $i$, to which the generator $g$ (or the consumer $d$) is connected. 

\underline{Complementary slackness}: The complementary slackness conditions are given by
\begin{subequations}
\label{eqcs}
    \begin{align}
        &\overline{\eta}_{L,ij}\cdot\left(F_{ij}^{\rm{lim}}-\beta_{ij}(\theta_i-\theta_j)\right)=0,  &&\!\!\!\!\!\!\!\!\!\!\!\!\!\forall(i,j)\in \mathcal{L},\label{c1}\\
        &\underline{\eta}_{L,ij}\cdot\left(F_{ij}^{\rm{lim}}+\beta_{ij}(\theta_i-\theta_j)\right)=0, &&\!\!\!\!\!\!\!\!\!\!\!\!\!\forall (i,j)\in \mathcal{L},\label{c2}\\
        &\overline{\eta}_{G,g}\cdot(P_{G,g}^{\rm{max}}-P_{G,g})=0,
        &&\!\!\!\!\!\!\!\!\!\!\!\!\!\forall g\in\mathcal{G}, \label{c7}\\
        &\underline{\eta}_{G,g}\cdot(P_{G,g}-P_{G,g}^{\rm{min}})=0,
        &&\!\!\!\!\!\!\!\!\!\!\!\!\!\forall g\in\mathcal{G},\label{c3}\\
        &\overline{\eta}_{D,d}\cdot(P_{D,d}^{\rm{max}}-P_{D,d})=0,
        &&\!\!\!\!\!\!\!\!\!\!\!\!\!\forall d \in \mathcal{D}, \label{c6}\\
        &\underline{\eta}_{D,d}\cdot(P_{D,d}-P_{D,d}^{\rm{min}})=0,
        &&\!\!\!\!\!\!\!\!\!\!\!\!\!\forall d \in \mathcal{D},\label{c4}\\
        & \pi_{g,d}\cdot(-\lambda_{G,g}-\lambda_{D,d}+\lambda_{Q,d}(\overline{Q}_{D,d}-&&\!\!\!\!\!\!\!\!\!\!\!\!\!\!\! e_{G,g}))=0,  \notag\\
        & \qquad\qquad&&\!\!\!\!\!\!\!\!\!\!\!\!\!\forall  g\!\in\!\mathcal{G}, d\!\in\! \mathcal{D}\label{c5},\\
         &\lambda_{Q,d}\cdot \sum_{g\in \mathcal{G}}\pi_{g,d}(\overline{Q}_{D,d}-e_{G,g})=0, &&\!\!\!\!\!\!\!\!\!\!\!\!\!\forall d\!\in\! \mathcal{D}.\label{carboncapcsc6}
    \end{align}
\end{subequations}

We then assign optimality conditions of problem \eqref{eq1coo}, i.e., primal feasibility (\ref{eq1coa})–(\ref{eq1cooi}), dual feasibility (\ref{carbonbothdualps1})-(\ref{carbonbothdualpd4}), and complementary slackness  (\ref{c1})-(\ref{carboncapcsc6}), to different market actors. For each market actor, we derive a corresponding primal problem. 

\textit{Generators}: We define the profit maximization problem for an individual generator $g\in\mathcal{G}$ whose optimality conditions are given by (\ref{eq1oc}), (\ref{carbonbothdualps1}), (\ref{carbonbothdualpd1}), (\ref{c7})-(\ref{c3}). We define the generator output $P_{G,g}$ as the primal variable, while $\overline{\eta}_{G,g}, \underline{\eta}_{G,g}$ are the dual variables and $\lambda_{P,i:g\in\mathcal{G}_i},~\lambda_{G,g}$ are input parameters arising from the price setter and carbon manager problems (described below). 
This leads to the following primal optimization problem for each generator $g\in\mathcal{G}$,
\begin{subequations}
    \label{eq22-2-a}
    \begin{align}
    \max_{P_{G,g}} ~~ &(\lambda_{P,i:g\in\mathcal{G}_i}+\lambda_{G,g}-c_{G,g})\cdot P_{G,g} \label{eq22a-a}\\
    \text{s.t.~~}  &P_{G,g}^{\min}\leq P_{G,g}\leq P_{G,g}^{\max}.\label{eq22b-a}
\end{align}
\end{subequations}
This problem is similar to the profit maximization problem for generators in the standard markets, except the objective \eqref{eq22a-a} includes the dual variable $\lambda_{G,g}$ associated with the carbon allocation constraint for generators (\ref{eq1cof})/(\ref{carbonbothcaloa-a}).

\textit{Consumers}: Each consumer $d\in \mathcal{D}$ aims to maximize their (carbon-dependent) utility by solving a problem whose optimality conditions are given by \eqref{eq1od}, \eqref{carbonbothdualps2},\eqref{carbonbothdualpd3},  \eqref{c6}-\eqref{c4}
We define $P_{D,d}$ as the primal variable and $\overline{\eta}_{D,d}, \underline{\eta}_{D,d}$ as dual variables, while $\lambda_{P,i:d\in\mathcal{D}_i},~\lambda_{D,d}$ are input parameters arising from the price setter and carbon manager problems. The primal utility maximization problem can then be defined as follows:
 \begin{subequations}
     \label{eq33-2-a}
     \begin{align}
    \max_{P_{D,d}} ~~&(u_{D,d}-(\lambda_{P,i: d\in \mathcal{D}_i}-\lambda_{D,d}))\cdot P_{D,d} \label{eq33a1-a}\\
    \text{s.t.~~} &P_{D,d}^{\min}\leq P_{D,d}\leq P_{D,d}^{\max}.\label{eq33a-a}
\end{align}
 \end{subequations}
This problem is similar to the utility maximization problem of consumers in standard markets, except the objective \eqref{eq33a1-a} also includes $\lambda_{D,d}$, the dual variable corresponding to the carbon allocation constraint for consumers (\ref{eq1cog})/(\ref{carbonbothcalob-a}).

\textit{Transmission owner}: 
The optimization problem for the transmission owner is based on the primal and dual constraints associated with the transmission limits and power flow constraints, with optimality conditions  (\ref{eq1cob})-(\ref{eq1coblim}), (\ref{eq1coe}), (\ref{carbonbothdualps3}), (\ref{carbonbothdualpd1}), (\ref{c1})-(\ref{c2}). We define $\theta$ as the primal variable and $\overline{\eta}_{L}, \underline{\eta}_{L}$ as dual variables, while $\lambda_{P}$ are the input variables arising from the price setter problem. These optimality conditions give rise to the following problem: 
\begin{align}
    \max_{\theta}\ ~~&\sum_{(i,j)\in \mathcal{L}}(\lambda_{P,j}-\lambda_{P,i})\beta_{ij}(\theta_i-\theta_j)\label{eqtr-2}\\
    \text{s.t.~~}  & {\rm Constraints}\text{ } \eqref{eq1cob}-\eqref{eq1coblim}, \text{ } \eqref{eq1coe}.\notag
\end{align}
Note that the optimization problem for the transmission owner is introduced solely for theoretical analysis. In practice, once $P_G$ and $P_D$ are determined, $\theta$ is governed by physical power laws.

\textit{Price setter}: The ISO solves the price setter problem to enforce the nodal power balance constraint for each bus $i\in \mathcal{N}$. This problem can be represented as the complementarity constraint (\ref{eq1coa}) (corresponding to the optimality condition of the price setter) as follows:
\begin{align}
\label{eqmc-2}
    & \sum_{d\in \mathcal{D}_i}P_{D,d}+\sum_{j:(i,j)\in \mathcal{L}}\beta_{ij}(\theta_i-\theta_j)=\sum_{g\in \mathcal{G}_i}P_{G,g}, \quad :\lambda_{P,i}.
\end{align}
In this problem, we define $\lambda_{P,i}$ as a variable, while $P_{G,g}$, $P_{D,d}$, and $\theta$ are input parameters arising from the generator, consumer, and the transmission owner problems, respectively.

\textit{Carbon manager}:
The carbon manager aims to solve the feasibility problem by optimally allocating carbon emissions from generators to consumers. 
The optimality conditions for the carbon allocation are given by (\ref{eq1cof})-(\ref{eq1cooi}), (\ref{carbonbothdualps5}), (\ref{carbonbothdualpd4}), (\ref{c5})-(\ref{carboncapcsc6}).
We define $\pi_{g,d}$ as the primal variables and $\lambda_{G,g}$, $\lambda_{D,d}$, and $\lambda_{Q,d}$ as the dual variables, while $P_{G,g}$ and $P_{D,d}$ are input parameters arising from the generator and consumer problems. This results in the following feasibility problem:
\begin{subequations}
      \label{carbonbothcalo-a}
      \begin{align}
    \max_{\pi} ~~&{\rm Constant}&&\!\!\!\!\!\!\!\!\!\!\!\label{carbonbothcaloobj-a}\\
    \text{s.t.~~}  
    & \sum_{d\in \mathcal{D}}\pi_{g,d} = P_{G,g},\ &&\qquad\forall g \in \mathcal{G},\ :~\lambda_{G,g}  \label{carbonbothcaloa-a}\\
    & \sum_{g\in\mathcal{G}}\pi_{g,d} = P_{D,d},\ &&\qquad  \forall d \in \mathcal{D},\ :~\lambda_{D,d}\label{carbonbothcalob-a}\\
    & \sum_{g\in\mathcal{G}}e_{G,g}\pi_{g,d} \le&&\!\!\!\!\!\!\!\!\!\!\!\!\!\!\!\!\!\!\!\!\!\!\!\! \sum_{g\in \mathcal{G}}\pi_{g,d}\overline{Q}_{D,d}, \ \forall d \in \mathcal{D},\ ~:~\lambda_{Q,d} \label{carbonbothcaloc-a}\\
    & \pi_{g,d}\geq 0,\ &&\qquad \forall g \in \mathcal{G}, \ \forall d \in \mathcal{D} \label{carbonbothcalod-a}.
\end{align}
\end{subequations}
The dual variables $\lambda_{G,g}$ and $\lambda_{D,d}$ for constraints (\ref{carbonbothcaloa-a}) and (\ref{carbonbothcalob-a}), become inputs to the generator and consumer optimization problems, respectively.

\section{Proof for Carbon Allocation Results}
\label{appendixcacp}
Consider two consumers $k$ and $h$, and two generators $l$ and $m$, with $\pi_{l,k}>0$ and $\pi_{m,h}>0$. 

For consumer $k$, the complementary slackness condition (\ref{c5}), together with $\pi_{l,k}>0$ and $\pi_{m,k}\ge 0$, implies the following:
\begin{align}
&-\lambda_{G,l}-\lambda_{D,k} +\lambda_{Q,k}(\overline{Q}_{D,k}-e_{G,l}) = 0 \label{eq:gen-cond11},\\
&-\lambda_{G,m}-\lambda_{D,k} +\lambda_{Q,k}(\overline{Q}_{D,k}-e_{G,m})\le 0.\label{eq:gen-cond21}
\end{align}
Subtracting (\ref{eq:gen-cond11}) from (\ref{eq:gen-cond21}) yields
\begin{equation}
  \lambda_{G,l}-\lambda_{G,m} +\lambda_{Q,k}(e_{G,l}-e_{G,m})\le 0. \label{eqccc1}
\end{equation}

Similarly, for consumer $h$, applying the complementary slackness condition (\ref{c5}) with $\pi_{m,h}>0$ and $\pi_{l,h}\ge 0$ yields:
\begin{equation}
  \lambda_{G,m}-\lambda_{G,l} +\lambda_{Q,h}(e_{G,m}-e_{G,l})\le 0. \label{eqccc2}
\end{equation}
Adding (\ref{eqccc1}) and (\ref{eqccc2}) leads to 
\begin{equation}
    (\lambda_{Q,k}-\lambda_{Q,h})(e_{G,l}-e_{G,m})\le 0.\label{eqccc3}
\end{equation}

If $\lambda_{Q,k}<\lambda_{Q,h}$ (resp. $\lambda_{Q,k}>\lambda_{Q,h}$), then $e_{G,l}\ge e_{G,m}$ (resp. $e_{G,l}\le e_{G,m}$). Recall that $\pi_{l,k}>0$ and $\pi_{m,h}>0$, consequently, low-carbon power is first allocated to the one with the more severe carbon congestion, i.e., consumer $h$ in our case. 

\section{Proof for Theorem \ref{theoremodv}}
\label{appendix2}
The dual constraint \eqref{carbonbothdualps5} requires that
\begin{equation}
    \lambda_{G,g}+\lambda_{D,d} -\lambda_{Q,d}(\overline{Q}_{D,d}-e_{G,g}) \geq 0,\label{ineq-cond-a}
\end{equation} 
for all generator-consumer pairs $(g,d)~\in\mathcal{G}\times\mathcal{D}$.
For any generator-consumer pair with a non-zero power allocation $\pi_{g,d}>0$, the complementary slackness condition \eqref{c5} requires 
\begin{equation}\lambda_{G,g}+\lambda_{D,d} -\lambda_{Q,d}(\overline{Q}_{D,d}-e_{G,g}) = 0,\label{eq-cond-a}
\end{equation}  
Further, from the constraints \eqref{eq1cof}, we know that all generators $g$ with $P_{G,g}>0$ must have $\pi_{g,q}>0$ for at least one load $q\in\mathcal{D}$. Thus, \eqref{eq-cond-a} holds for at least one load $q\in\mathcal{D}$.

We next prove the ordering of the generator carbon adjustments.
Consider two generators $l$ and $m$ with carbon emission factors $e_{G,l} \leq e_{G,m}$, and a consumer $k$ that is served by generator $m$, i.e. $\pi_{m,k}>0$. We then have that
\begin{align}
    &\lambda_{G,m}+\lambda_{D,k} - \lambda_{Q,k}(\overline{Q}_{D,k}-e_{G,m})=0\label{eq:gen-cond1-a},\\
    &\lambda_{G,l}+\lambda_{D,k} -\lambda_{Q,k}(\overline{Q}_{D,k}-e_{G,l})\ge 0.\label{eq:gen-cond2-a}
\end{align}
By subtracting \eqref{eq:gen-cond1-a} from \eqref{eq:gen-cond2-a}, we obtain the expression 
\begin{equation}
    \lambda_{G,l}-\lambda_{G,m} \geq \lambda_{Q,k}(e_{G,m}- e_{G,l})\geq 0 \label{eq:gen-cond-result-a},
\end{equation}
where the last inequality follows from the dual feasibility constraint (\ref{carbonbothdualpd4}), i.e., $\lambda_{Q,k}\ge 0$, and 
$e_{G,l} \leq e_{G,m}$. From \eqref{eq:gen-cond-result-a}, we can thus conclude that all generators $k$ with an emissions factor $e_{G,m} \geq e_{G,l}$  will have a smaller carbon adjustment $\lambda_{G,m}\leq\lambda_{G,l}$ compared to generator $h$. Furthermore, when generators \(l\) and \(m\) have the same carbon factor, applying the above analysis to \(e_{G,l}\ge e_{G,m}\) with \(\pi_{l,k}>0\) and \(\pi_{m,k}\ge 0\) yields the stronger conclusion that \(\lambda_{G,l}=\lambda_{G,m}\).
 
Repeating this analysis for all generators $g$ in order of increasing emissions factor $e_{G,g}$, we can show that the generator with the smallest emissions factor $e_{G,g}$ will have the highest $\lambda_{G,g}$, the generator with the second smallest emissions factor $e_{G,g}$ will have the second highest $\lambda_{G,g}$, and so on. Thus, a set of generators $\mathcal{G}$ with \emph{increasing} emission factors $e_{G,(1)} \leq e_{G,(2)} \leq \cdots \leq e_{G,(|\mathcal{G}|)}$ will have decreasing carbon adjustments
$$ \lambda_{G,(1)}\geq\lambda_{G,(2)}\geq\cdots \geq\lambda_{G,(|\mathcal{G}|)}.$$

\section{Proof for Theorem \ref{theoremodv4}}
\label{appendixtheocap}

Consider two consumers $k$ and $h$ with carbon caps $\overline{Q}_{D,k}\le \overline{Q}_{D,h}$, and a generator $g$ that serves consumer $k$, i.e. $\pi_{g,k}>0$\footnote{From the constraints \eqref{eq1cof}, \eqref{eq1cog}, we know that all consumers $d$ with $P_{D,d}>0$ must have $\pi_{g,d}>0$ for at least one generator $g\in\mathcal{G}$. Thus, \eqref{eq:Prof3_1_2} holds for at least one generator $g\in\mathcal{G}$.}. 

For consumer $k$, the complementary slackness in \eqref{c5} yields
\begin{equation}
\pi_{g,k}\cdot(-\lambda_{G,g}-\lambda_{D,k}+\lambda_{Q,k}(\overline{Q}_{D,k}-e_{G,g}))=0, \forall g\in \mathcal{G}.\label{eq:Prof3_1_2}  
\end{equation}
Summing over all $g$ of \eqref{eq:Prof3_1_2}, we obtain 
\begin{equation}
 -\sum_{g\in \mathcal{G}}\lambda_{G,g}\pi_{g,k}-\sum_{g\in \mathcal{G}}\lambda_{D,k}\pi_{g,k}+\lambda_{Q,k}\left(\sum_{g\in \mathcal{G}} \pi_{g,k}(\overline{Q}_{D,k}- e_{G,g})\right)=0.\label{eq:Prof3_1_3}
\end{equation}
By complementary slackness \eqref{carboncapcsc6}, the last term in \eqref{eq:Prof3_1_3} vanishes. Consequently, \eqref{eq:Prof3_1_3} reduces to
\begin{equation}
 -\sum_{g\in \mathcal{G}}\lambda_{G,g}\pi_{g,k}-\sum_{g\in \mathcal{G}}\lambda_{D,k}\pi_{g,k}=0.\label{eq:2Prof3_1_3}
\end{equation}

For consumer $h$, given the primal feasibility $\pi_{g,h}\ge 0$, the dual feasibility \eqref{carbonbothdualps5} yields 
\begin{equation}
-\lambda_{G,g}-\lambda_{D ,h}+\lambda_{Q,h}(\overline{Q}_{D,h}-e_{G,g})\le0, \forall g\in\mathcal{G}, \label{equapih}
\end{equation}
Multiplying both sides  of (\ref{equapih}) by $\pi_{g,k}$ (which is positive) and summing over all $g$, we obtain 
\begin{equation}
-\sum_{g\in \mathcal{G}}\lambda_{G,g}\pi_{g,k}-\sum_{g\in \mathcal{G}}\lambda_{D ,h}\pi_{g,k}+\lambda_{Q,h}\left(\sum_{g\in \mathcal{G}} \pi_{g,k}(\overline{Q}_{D,h}-e_{G,g})\right)\le0\label{eq:Prof3_1_1}, 
\end{equation}
Substitute the right side zero of \eqref{eq:Prof3_1_1} with \eqref{eq:2Prof3_1_3} and rearrange the remaining terms, we get
\begin{equation}
    (\lambda_{D,k}-\lambda_{D,h})\sum_{g\in \mathcal{G}}\pi_{g,k}+\lambda_{Q,h}\left(\sum_{g\in \mathcal{G}} \pi_{g,k}(\overline{Q}_{D,h}-e_{G,g})\right)\leq 0\label{eq:Prof3_1_4}
\end{equation}
Carbon allocation constraint \eqref{eq1cho} and $\overline{Q}_{D,k}\le \overline{Q}_{D,h}$ yield 
\begin{equation}
    \sum_{g\in \mathcal{G}} e_{G,g}\pi_{g,k}\leq\sum_{g\in \mathcal{G}}\overline{Q}_{D,k}\pi_{g,k}\leq\sum_{g\in \mathcal{G}}\overline{Q}_{D,h} \pi_{g,k}.
\end{equation}
By dual feasibility \eqref{carbonbothdualpd4}, \(\lambda_{Q,h}\ge 0\), so the second term in \eqref{eq:Prof3_1_4} is nonnegative. Hence, from \eqref{eq:Prof3_1_4} we obtain 
\begin{equation}
    (\lambda_{D,k}-\lambda_{D,h})\sum_{g\in \mathcal{G}}\pi_{g,k}\leq 0\label{eq:Prof3_1_5}
\end{equation}
As $\sum_{g\in \mathcal{G}}\pi_{g,k}=P_{D,k}>0$, then we get $\lambda_{D,k}\leq\lambda_{D,h}$. From \eqref{eq:Prof3_1_5}, we can thus conclude that all consumers $h$ with a carbon cap $\overline{Q}_{D,h} \leq \overline{Q}_{D,k}$  will have a smaller carbon adjustment $\lambda_{D,h}\leq\lambda_{D,k}$ compared to consumer $k$. Furthermore, when consumers \(k\) and \(h\) have the same carbon cap, applying the above analysis to \(\overline{Q}_{D,h}\le \overline{Q}_{D,k}\) with \(\pi_{g,h}>0\) and \(\pi_{g,k}\ge 0\) yields the stronger conclusion that \(\lambda_{D,k}=\lambda_{D,h}\).

Repeating this analysis for all consumers $d$ in order of increasing carbon caps $\overline{Q}_{D,d}$, we can show that the consumer with the smallest carbon cap $\overline{Q}_{D,d}$ will have the lowest $\lambda_{D,d}$, the consumer with the second smallest carbon cap $\overline{Q}_{D,d}$ will have the second lowest $\lambda_{D,d}$, and so on. Thus, a set of consumers $\mathcal{D}$ with \emph{increasing} carbon caps $\overline{Q}_{D,(1)} \leq \overline{Q}_{D,(2)} \leq \cdots \leq \overline{Q}_{D,(|\mathcal{D}|)}$ will have increasing carbon adjustments
$$ \lambda_{D,(1)}\leq\lambda_{D,(2)}\leq\cdots \leq\lambda_{D,(|\mathcal{D}|)}.$$

\section{Proof for Market Clearing Properties of Carbon Cap Model}
\label{appendix3}
We first prove that our carbon cap model is revenue adequate, that is, the payment to the ISO from the consumers is always higher than or equal to their total payments to generators, the transmission owner, and the carbon manager. 
\begin{proposition}
\label{prop}
Our model satisfies revenue adequacy. 
\label{prop:revenue}
\end{proposition}
\begin{proof}
To prove revenue adequacy, we need to show that, at optimum, the following inequality holds,
    \begin{align}
        &\sum_{d\in \mathcal{D}}(\lambda_{P,i:d\in \mathcal{D}_i}-\lambda_{D,d})P_{D,d}
        -\sum_{g\in \mathcal{G}}(\lambda_{P,i:g\in \mathcal{G}_i}+\lambda_{G,g})P_{G,g}
        \notag\\
        &\qquad-\!\sum_{i\in \mathcal{N}}\lambda_{P,i}\!\!\!\! 
        \sum_{j:(i,j)\in \mathcal{L}}\!\!\!\beta_{ij}(\theta_j-\theta_i)\!\geq\! 0.\label{eq20}
    \end{align}
To achieve this, we first multiply $\lambda_{P,i}$ on both sides of the power balance constraint (\ref{eq1coa}), sum across all buses and rearrange terms to obtain
    \begin{align}
        &\sum_{d\in \mathcal{D}}\lambda_{P,i:d\in \mathcal{D}_i}P_{D,d}-\sum_{g\in \mathcal{G}}\lambda_{P,i:g\in \mathcal{G}_i}P_{G,g} \notag\\
        &\qquad+\sum_{i\in \mathcal{N}}\lambda_{P,i}\sum_{j:(i,j)\in \mathcal{L}}\beta_{ij}(\theta_i-\theta_j)=0.\label{eq22u}
    \end{align}
By subtracting (\ref{eq22u}) from (\ref{eq20}) and rearranging the remaining terms, we get the following condition for revenue adequacy:
\begin{equation}
\sum_{d\in \mathcal{D}}\lambda_{D,d}P_{D,d}+\sum_{g\in \mathcal{G}}\lambda_{G,g}P_{G,g}\leq 0.\label{eq23}
\end{equation}
Using (\ref{eq1cof}), (\ref{eq1cog}) to express $P_{D,d},~P_{G,g}$ in terms of $\pi$, the left-hand side of \eqref{eq23} becomes
\begin{align}
\nonumber
&\sum_{d\in \mathcal{D}}\lambda_{D,d}\!\sum_{g\in \mathcal{G}}\!\pi_{g,d}+\!\!\sum_{g\in \mathcal{G}}\lambda_{G,g}\!\sum_{d\in \mathcal{D}}\!\pi_{g,d}
\label{eq:profE_1}
\\
=&\sum_{g\in \mathcal{G}}\sum_{d\in \mathcal{D}}\pi_{g,d}(\lambda_{D,d}+\lambda_{G,g})\\
=& \sum_{g\in \mathcal{G}}\sum_{d\in \mathcal{D}}\pi_{g,d}\lambda_{Q,d}(\overline{Q}_{D,d}-e_{G,g})= 0.
\end{align}
The equality ~\eqref{eq:profE_1} arises from the fact that $\pi_{g,d}\ge0$ and, for $\pi_{g,d}>0$, the complementary slackness condition \eqref{c5} requires that
    $\lambda_{G,g}+\lambda_{D,d} - \lambda_{Q,d}(\overline{Q}_{D,d}-e_{G,g}) = 0\label{equ26}$. The last equality arises from the complementary slackness condition \eqref{carboncapcsc6}.
This shows that the proposed market-clearing mechanism is revenue adequate and, in fact, budget balanced since \eqref{eq20} will be satisfied with equality. 
\end{proof}

The individual rationality property implies that generators and consumers have an incentive to participate in the market (rather than opting out), which requires that they always recover their operational costs and do not incur a loss. We then prove that our model satisfies cost recovery for the case where $P_{G}^{\min}=P_{D}^{\min}=0$.
\begin{proposition}
\label{prop}
Our model satisfies individual rationality given $P_{G}^{\min}=P_{D}^{\min}=0$. 
\end{proposition}
\begin{proof}
Cost recovery for individual participants is ensured when we can guarantee a positive objective function value for all generators and consumers,
\begin{align}
    (\lambda_{P,i:g\in \mathcal{G}_i}+\lambda_{G,g}-c_{G,g})P_{G,g}&\ge 0, \label{eq:gen_cost_recovery}\\
    (u_{D,d}-\lambda_{P,i:d\in \mathcal{D}_i}+\lambda_{D,d})P_{D,d}&\ge 0. \label{eq:load_cost_recovery}
\end{align} 
If $P_{G}^{\min}=P_{D}^{\min}=0$ for all generators and consumers, we can always set $P_{G,g}=P_{D,d}=0$ to satisfy \eqref{eq:gen_cost_recovery}, \eqref{eq:load_cost_recovery}.
\end{proof}
Note that if $P_{G}^{\min}>0$ or $P_{D}^{\min}>0$, individual rationality is not guaranteed (as is the case in current electricity markets). 

\section{Generation and Profit Changes between Carbon Cap Model and Carbon Cost Model}
\label{appendixF}
\begin{figure*}[!t]
        \centering
        \includegraphics[width=\linewidth]{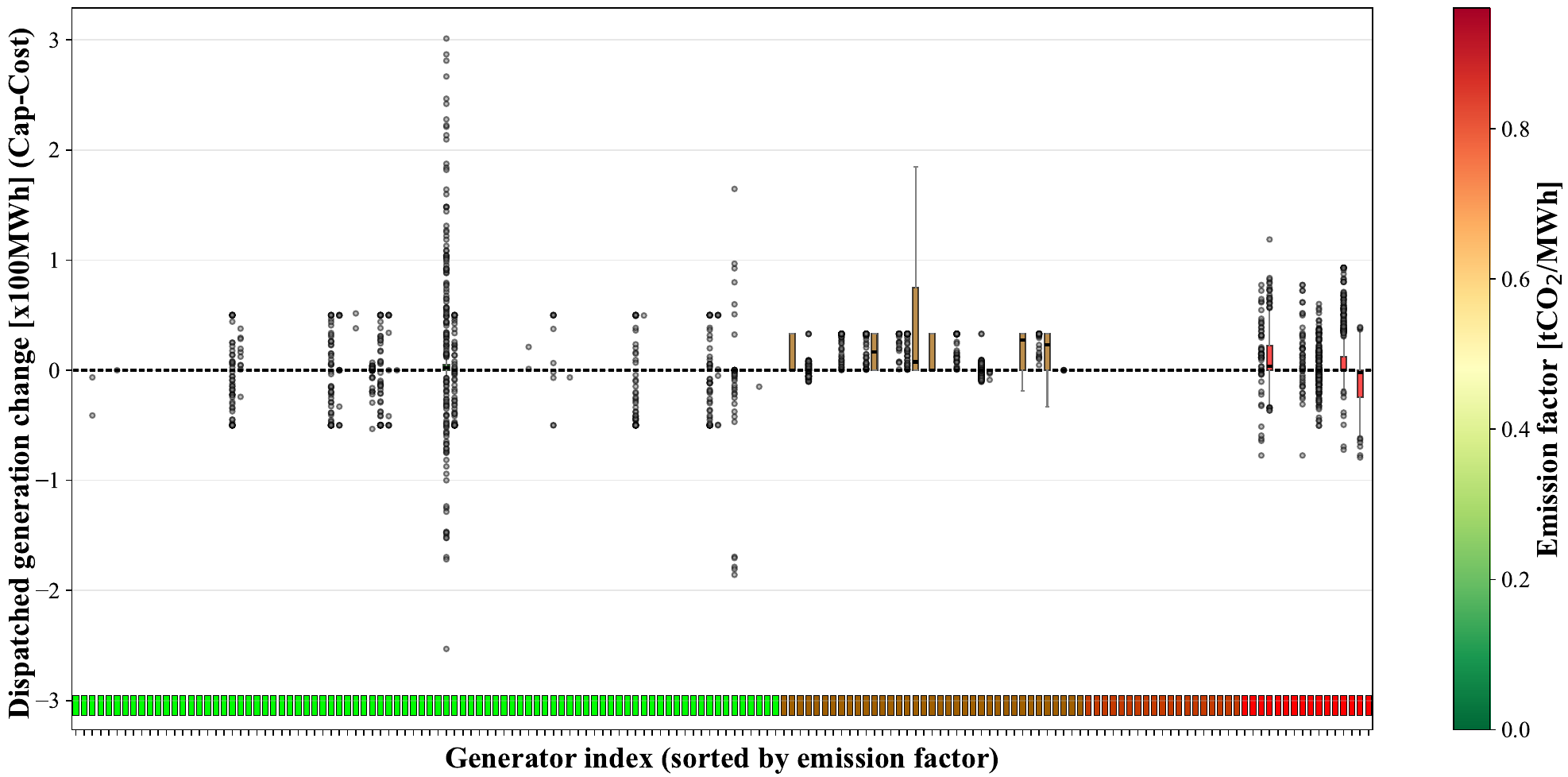}
    \caption{\small Dispatched generation change between the carbon cap model and the carbon cost model.}
    \label{fig:twomodels-gen}
\end{figure*}

\begin{figure*}[!t]
        \centering
        \includegraphics[width=\linewidth]{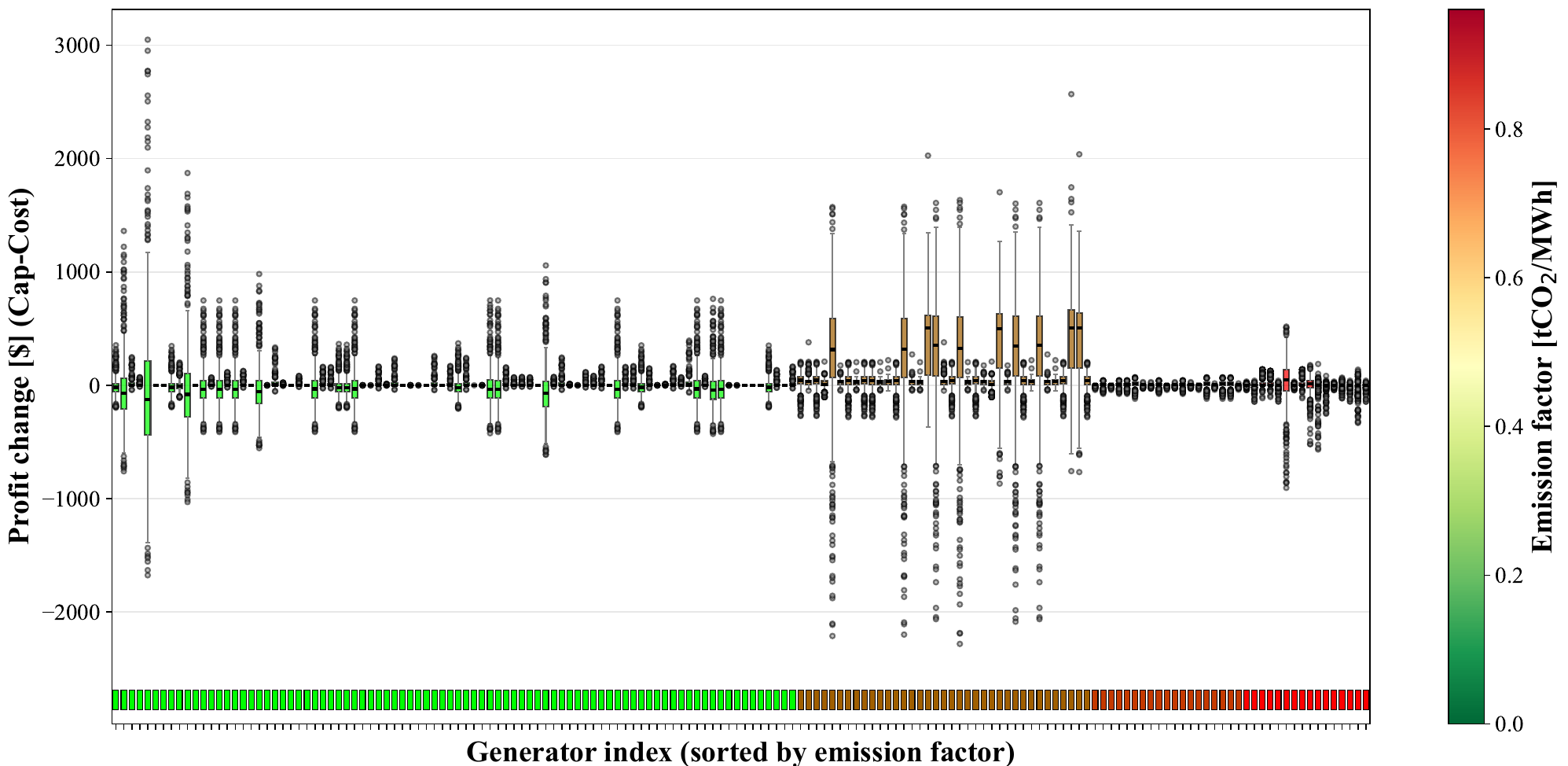}
    \caption{\small Generator profit change between the carbon cap model and the carbon cost model.}
    \label{fig:twomodels-genprofit}
\end{figure*}

This appendix presents the boxplot distributions of dispatched generation changes (Fig. \ref{fig:twomodels-gen}) and generator profit changes (Fig. \ref{fig:twomodels-genprofit}) between the carbon cap model and the carbon cost model. In both figures, the x-axis denotes generators sorted by their carbon emission factors, which are additionally mapped onto a color bar on the right. Colored rectangular patches at the bottom categorize generator fuel types, arranged in ascending order of carbon emission factors from the cleanest units on the left to the highest emitters on the right. Within each boxplot, the upper and lower box boundaries represent the 75th and 25th percentiles, while the solid black horizontal line denotes the median. Isolated dots representing outliers. The y-axes measure the dispatched generation differential in Fig. \ref{fig:twomodels-gen} and the profit differential in Fig. \ref{fig:twomodels-genprofit}.

Fig. \ref{fig:twomodels-gen} indicates that the dispatched generation for the majority of units remains identical across both models. Notably, under the carbon cap model, generation increases for six natural gas units and two coal units, whereas one coal unit exhibits a decrease in dispatched power. The increase in output from natural gas units demonstrates that the incremental load is mainly absorbed by these flexible, mid-to-high efficiency units. The reverse change in the coal units is mainly because some coal units are cheaper than others.

Figure \ref{fig:twomodels-genprofit} demonstrates that more than six natural gas generators capture higher profits under the carbon cap model. This profit expansion extends to several gas units that do not experience any increase in dispatched power, indicating that they benefit directly from higher carbon-adjusted prices under the carbon cap model. Conversely, most renewable generators see a slight decline in profit under the carbon cap model compared to the carbon cost model, while only two coal generators register marginal profit gains.




\end{document}